\documentclass{article}
\usepackage[english]{babel}

\usepackage[tbtags]{amsmath}
\usepackage{amsthm}
\usepackage{amsfonts,amssymb,mathrsfs,amscd}
\usepackage{tikz}
\usetikzlibrary{arrows.meta}
\usepackage{array}
\usepackage[a4paper,hmargin=2.5cm,vmargin=2.5cm]{geometry}
\usepackage[hidelinks]{hyperref}
\numberwithin{equation}{section}
\newtheorem{theorem}{Theorem}
\newtheorem{lemma}{Lemma}[section]
\newtheorem{propos}{Proposition}
\newtheorem{corollary}{Corollary}
\theoremstyle{definition}

\newtheorem{remark}{Remark}

\newcommand{\bul}[1]{\par\smallskip\noindent$\bullet\,\,\,$ {\it #1}}

\newcommand{\spc}{\mathcal}          
\newcolumntype{L}[1]{>{\raggedright\arraybackslash}p{#1}}
\tikzset{
  gv/.style={circle,draw=black,fill=white,inner sep=1.7pt},
  xv/.style={circle,draw=black,fill=black,inner sep=1.6pt},
  hv/.style={circle,draw=black,fill=black!35,inner sep=1.7pt},
  pv/.style={circle,draw=black,fill=white,inner sep=0.8pt},
  every node/.style={font=\scriptsize}}

\date{}
\begin{document}
\title{Reconstruction of Kirchhoff graphs with\\ commensurable edge lengths from\\
the boundary response and the eikonal algebra}
\author{Aleksandr Kaplun\footnote{Faculty of Civil and Environmental
Engineering, Technion -- Israel Institute of Technology, Haifa,
Israel.\,\, E-mail: \href{mailto:a.kaplun.work@gmail.com}{a.kaplun.work@gmail.com}.\,\,
Homepage: \url{https://a-kaplun-mphys.github.io}.}}

\maketitle

\begin{abstract}
We consider the inverse problem for a metric graph with Kirchhoff
conditions at the interior vertices: to recover the edges, their lengths and
the way they are connected from the response of the boundary to waves. For trees and
for graphs with rationally independent edge lengths the problem is
solved. Graphs with cycles and commensurable edge lengths are in general not covered by the
known theorems, and for them the solution need not be unique. We
present a finite procedure which works for every such graph. It yields all Kirchhoff graphs with the given response whose edge lengths are multiples of a given step, and
thus decides whether the graph is determined by its response in this class. The procedure uses the amplitudes of the returning
pulses and their arrival times, which are described by the eikonal algebra of
the graph. The value of this algebra at the vertices gives a
finite-dimensional space in which every vertex is represented by a
vector, and the amplitudes give the operator of the random walk in this space. The graph is
built from the boundary inwards, one time step after another, and every step is tested by
the pulses which have had time to return from it. We describe two sources of non-uniqueness, which also occur for graphs without loops and parallel edges,
show that an unknown potential on the edges does not prevent the graph from being found, and report computations with small and random graphs.
\end{abstract}

\noindent{\small{\bf Keywords:} metric graph, quantum graph, Kirchhoff conditions, inverse problem, commensurable edge lengths, boundary control method,
eikonal algebra, random walk. {\bf MSC 2020:} Primary 35R30; Secondary 34B45, 35R02, 05C50, 81Q35.\par}

\section{Introduction}\label{sec intro}

\subsection{Statement of the problem}\label{ssec problem}

A metric graph is a network of intervals connected at their ends. Let waves
propagate along its edges with unit speed and be scattered at the interior vertices according to the
Kirchhoff conditions. A metric graph with these conditions will be called a {\it Kirchhoff graph}. The graph is accessible only at its {\it boundary}, the
set $\Gamma$ of its free ends: a short pulse is sent into one of them, and
the pulses which arrive at all of them are recorded. This record is the {\it
response} of the graph. The inverse problem is

\begin{center}
\parbox{0.86\textwidth}{\it given the response, find the graph: the vertices, the edges and
their lengths.}
\end{center}

\noindent Possible applications are the nondestructive testing of elastic and electric networks \cite{Bel_trees}, nanoelectronics and quantum waveguides
\cite{AvdMikhNur_2017}. In experiments such graphs are modeled by microwave networks \cite{KurasovEtAl_2025}.

\begin{figure}[h]
\centering
\begin{tikzpicture}[scale=1.05]
  \draw[dashed,rounded corners=14pt,fill=black!5] (-1.75,-1.62) rectangle (1.75,1.25);
  \node at (0,-0.15) {\normalsize ?};
  \node[gv,label=above:$\gamma_1$] (g1) at (0,1.75) {};
  \node[gv,label=left:$\gamma_2$] (g2) at (-2.3,-1.3) {};
  \node[gv,label=right:$\gamma_3$] (g3) at (2.3,-1.3) {};
  \draw (g1)--(0,1.25) (g2)--(-1.75,-1.05) (g3)--(1.75,-1.05);
  \draw[-{Stealth[length=4pt]}] (3.1,0)--node[above]{\small response}(4.9,0);
  \begin{scope}[xshift=8cm]
  \node[gv,label=above:$\gamma_1$] (g1) at (0,1.75) {};
  \node[gv,label=left:$\gamma_2$] (g2) at (-2.5,-1.4) {};
  \node[gv,label=right:$\gamma_3$] (g3) at (2.5,-1.4) {};
  \node[xv,label=left:$x_1$] (x1) at (0,1.05) {};
  \node[xv,label=below:$x_2$] (x2) at (-1.75,-1.05) {};
  \node[xv,label=below:$x_3$] (x3) at (1.75,-1.05) {};
  \node[hv,label=below:$b$] (b) at (0,-0.1) {};
  \draw (g1)--node[right]{$1$}(x1) (g2)--node[above]{$1$}(x2) (g3)--node[above]{$1$}(x3);
  \draw (x1)--node[left]{$2$}(x2) (x2)--node[below]{$3$}(x3) (x1)--node[right]{$1$}(b)
        (b)--node[above]{$2$}(x2) (b)--node[above]{$2$}(x3);
  \draw (x1) to[bend left=42] node[right]{$5$} (x3);
  \end{scope}
\end{tikzpicture}
\caption{Left: what is given. Right: what has to be found. The vertex $b$ is {\it hidden}: neither a boundary edge nor a tree is attached to it.}\label{Fig example}
\end{figure}
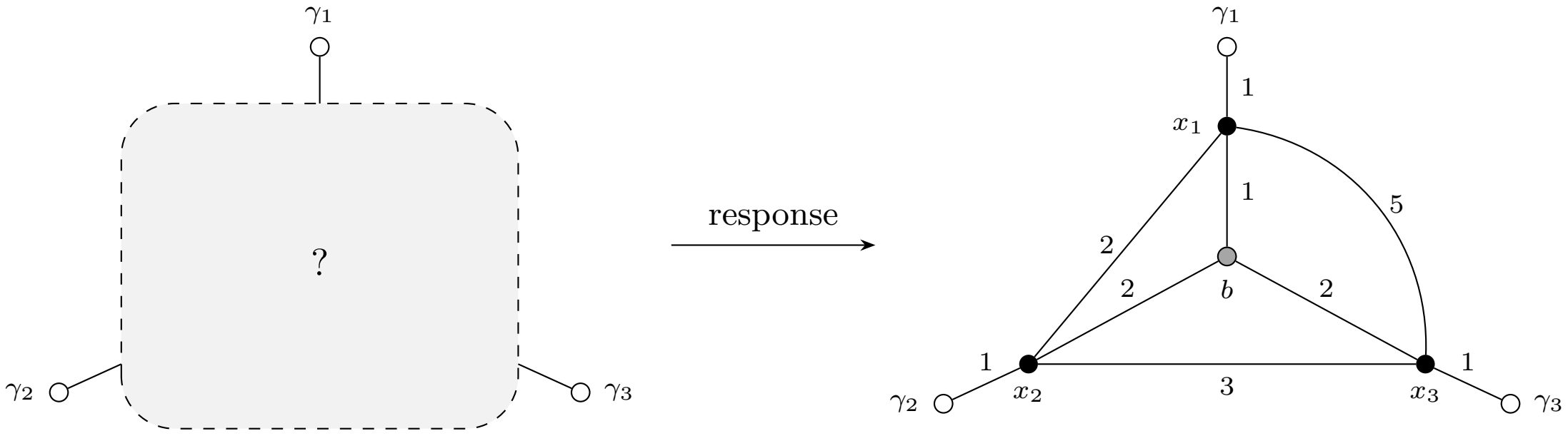

We consider the case of {\it commensurable} lengths: all edge lengths are
integer multiples of a number $h>0$, as in a network assembled from pieces of equal length. We look for a direct procedure in which every step has a clear meaning
and which needs no information about the graph except the response and the step $h$. The procedure presented below yields all such graphs with the given response. If there is
only one, the network is identified; otherwise one sees which alternatives have to be excluded by other measurements. The data are assumed to be exact; for data with
errors see Section~\ref{ssec open}. Figure~\ref{Fig example} shows the graph which serves as the main example throughout the paper.

\subsection{Known results and open problems}\label{ssec known}

\bul{Trees.} For graphs without cycles the problem is solved, even for the Schr\"odinger operator with an unknown potential on the edges: the tree, the lengths and the
potential are determined by the response \cite{AvdKur_2008}. For networks of strings with variable density this was shown earlier: the tree and the density are
determined by the spectral data \cite{Bel_trees,BelVak}. If the tree and the lengths are known, the potential can be found from the Titchmarsh--Weyl matrix or from
several spectra \cite{BrownWeikard,Yurko_trees}; for star graphs the vertex conditions can be found, too \cite{AvdKurNow_2010}. The standard algorithm is
{\it leaf peeling} \cite{AvdKur_2008,AvdMikhNur_2017}: the boundary edges are found and removed, the data are recalculated for the
smaller tree, and the procedure is repeated.

\bul{Rationally independent lengths.} If the edge lengths are linearly independent over $\mathbb Q$ and there are no
vertices of valence two, then the spectrum alone determines the graph among all graphs with these properties, by the trace formula
(\cite{GutkinSmilansky} for graphs without loops and parallel edges, \cite{KurasovNowaczyk_2005} in general): the periodic paths can be recognized by their lengths.
It is enough that the lengths of edges situated close to each other are independent \cite[Sect.~9.4]{Kurasov_book}. For rationally dependent
lengths this argument can fail, since different paths may have equal lengths. The spectrum then determines the total length and the Euler characteristic
\cite[Ch.~9]{Kurasov_book}, and further necessary conditions of isospectrality are known for graphs without loops and without cycles whose edges have pairwise
rationally dependent lengths \cite{EKK_2014}, but in general the graph is not determined.

\bul{Cycles.} If the graph has cycles, leaf peeling stops at the {\it core}, the
largest subgraph without free ends. For graphs in which every point is determined by its distances to the boundary vertices, the presence of cycles can be recognized
from the boundary data \cite{Belishev_Wada_2009}, but this does
not give the cycles themselves. Graphs which are known to have only one cycle are considered in
\cite{AvdEdw_2025,Kurasov_2009,Yurko_cycle} and \cite[Ch.~23]{Kurasov_book}. For several cycles the strongest results known to us are those of
Kurasov \cite[Ch.~21--23]{Kurasov_book}: the core is cut at the {\it contact points}, i.e., at the vertices to which trees or boundary edges were attached, so that the
waves can be observed there. If the pieces are trees, any two of them have at most one common vertex, no piece has two ends at the
same vertex, and their Dirichlet spectra are pairwise disjoint, then the graph and the potential are determined \cite[Theorem~21.6]{Kurasov_book}; the magnetic
fluxes through the cycles, if they can be varied, give additional information. For zero potential and commensurable
lengths the condition on the spectra never holds: if the lengths are in $h\mathbb N$, then $(2\pi/h)^2$ is a
Dirichlet eigenvalue of every piece, with the eigenfunction $\sin(2\pi x/h)$ along a path between two ends of the piece and zero
elsewhere. This concerns neighboring pieces as well. Therefore the weaker form of the condition, which admits common eigenvalues of pieces far from each other
\cite[p.~529]{Kurasov_book}, does not hold either.

\bul{Other vertex conditions.} If the lengths are rationally independent and there are no loops, then for almost all vertex conditions the scattering matrix
determines the graph and, up to a gauge transformation, the
conditions \cite{KostrykinSchrader_2006}. Commensurable lengths are excluded there, and the Kirchhoff conditions do not belong to the generic set.

\bul{Equal edges.} If all edges have the same length, the spectrum is expressed in terms of that of the random walk on the vertices
\cite{Below_1985}, and the problem becomes discrete. If the graph has no loops and parallel edges and at most six vertices, or if it is a tree with at most nine, it
is determined by the scattering on one attached half-line together with the eigenvalues of the graph with this half-line \cite{MugnoloPivovarchik_2023}; this is
proved by comparing all such graphs. For finite weighted
graphs without loops and parallel edges a theory parallel to that of Riemannian manifolds was developed in \cite{BIKL_2023,BILL_2023}. A graph is determined by its
boundary data among the graphs with the following property: every set of at least two interior vertices contains two vertices each of which is the unique nearest
point of this set to some boundary vertex (the {\it
two-points condition}). By \cite[Theorem~4.1]{BEILL_2024} the same is true for metric graphs with equal edges. The two-points condition fails, for example, if the
graph contains a loop of at least two edges or two equal parallel chains of at least two edges. It
also fails for the graph of Figure~\ref{Fig example} subdivided into edges of length $1$. Under the same condition on the perturbed part, the scattering matrix of a local
perturbation of a periodic lattice with equal edges determines the structure of the graph \cite[Theorem~7.2]{BEILL_2024}.

\bul{Non-uniqueness.} There are isospectral graphs \cite{BandParzBenShach,GutkinSmilansky,KurasovEtAl_2025,KurasovMuller_2024} and graphs with equal or conjugate
scattering matrices \cite{BandSawSmil_2010,BomanKurasov_2005,KurasovEtAl_2025,KurasovStenberg_2002}; in all examples with Kirchhoff conditions at least one of the
graphs has rationally dependent lengths. They are obtained by special
constructions; for example, points which are exchanged by a symmetry of the graph fixing the boundary can be glued together without changing the response
\cite{BomanKurasov_2005,KurasovMuller_2024,KurasovStenberg_2002}. We know of no method which finds {\it all} graphs with a given response.

\bul{Eikonal algebras.} The eikonal of a boundary vertex $\gamma$ is a self-adjoint operator which describes how the
region reached by the waves from $\gamma$ grows with time; on a manifold, where the waves are sent from open parts $\sigma$ of the boundary, it is the operator of
multiplication by the distance to $\sigma$.
The eikonals generate a $C^*$-algebra, which is determined by the response, and a Riemannian manifold can be recovered from
this algebra \cite[Sect.~1.6]{Bel_UMN}. On a graph this algebra is in general noncommutative, since the waves
from different vertices interfere; its structure was studied in
\cite{Belishev_Kaplun_2018,Belishev_Kaplun_2022,BK_2026,Belishev_Wada_2015,Kaplun_2021}, with the aim of using it in the inverse
problem. However, it was not clear how much information about a graph with cycles it contains and how it can be used to recover the graph (see the questions at the
end of \cite{BK_2026}).

\smallskip
\noindent Table~\ref{Tab known} summarizes the situation. For graphs with cycles and commensurable lengths which do not satisfy the two-points condition the following gaps remain.
\begin{itemize}
\item[(G1)] We know of no theorem and no algorithm for the recovery of such a graph from its response if it has loops (for one loop without other cycles see
\cite[Sect.~23.2]{Kurasov_book}),
parallel edges, or several pieces of the core between the same contact points.
\item[(G2)] We know of no method for {\it hidden} vertices, i.e., branching vertices of the core with nothing attached
to them. They are not contact points, and the pieces between the contact points need not be trees; even if they are, two of them may have several common vertices, as in
Figure~\ref{Fig example}.
\item[(G3)] The solution need not be unique, and we know of no way to find all solutions or to recognize that a graph is determined by its
response.
\item[(G4)] The role of the eikonal algebra in the reconstruction of graphs with cycles is not clear.
\end{itemize}

\begin{table}[t]
\centering
\footnotesize
\renewcommand{\arraystretch}{1.25}
\begin{tabular}{|L{3.4cm}|L{4.8cm}|L{2.9cm}|L{3.0cm}|}
\hline
Class of graphs & Assumptions & Reference & Commensurable lengths and cycles\\
\hline
trees & no cycles & \cite{AvdKur_2008,Bel_trees,BelVak} & cycles excluded\\
\hline
generic lengths & rational independence, no vertices of valence two & \cite{GutkinSmilansky,KurasovNowaczyk_2005} & excluded\\
\hline
generic vertex conditions & rational independence, no loops, exceptional set of conditions excluded & \cite{KostrykinSchrader_2006} & excluded; Kirchhoff not covered\\
\hline
cycles cut by contact points & pieces are trees with at most one common vertex and no two ends at the same vertex, disjoint Dirichlet spectra & \cite{Kurasov_book} & spectra are never disjoint for zero potential\\
\hline
equal edges, one lead & no loops and parallel edges, at most six vertices (trees: nine) & \cite{MugnoloPivovarchik_2023} & by comparison of all graphs\\
\hline
weighted discrete graphs, metric graphs with equal edges & no loops and parallel edges, two-points condition & \cite{BIKL_2023,BILL_2023}, \cite{BEILL_2024} & fails for loops and equal parallel edges\\
\hline
{\bf this paper} & {\bf lengths in} $h\mathbb N$, $h$ {\bf known} & Theorem~\ref{Th main} & {\bf all graphs, all solutions}\\
\hline
\end{tabular}
\caption{Results on the reconstruction of an unknown graph from its boundary or spectral data.}\label{Tab known}
\end{table}

\subsection{Main results}\label{ssec results}

Let $\mathcal G_h$ be the class of compact connected metric graphs, other than a single edge, with
nonempty boundary $\Gamma$, Kirchhoff conditions at the interior vertices and all edge lengths in $h\mathbb N$; loops and parallel edges are allowed. A graph in $\mathcal
G_h$ without them is called {\it simple}. The main
result is the procedure of Section~\ref{sec procedure}.

\begin{theorem}\label{Th main}
Let $\Omega\in\mathcal G_h$. The procedure of Section~\ref{sec procedure} uses only the response of
$\Omega$ on the time interval $(0,2|\Omega|+h]$, where $|\Omega|$ is the total length, which need not be known in advance. It
terminates after finitely many steps and yields, up to isometries fixing $\Gamma$, all graphs in $\mathcal G_h$ with the
boundary $\Gamma$ and the response of $\Omega$; $\Omega$ is among them. In
particular, $\Omega$ is determined by its response in the class $\mathcal
G_h$ if and only if the procedure gives exactly one graph.
\end{theorem}

\noindent No other assumption is made. The gaps (G1)--(G4) are closed as follows.
\begin{itemize}
\item[(G1)] The theorem holds for any number of cycles and allows loops and parallel edges. No
condition on spectra is needed; all computations are carried out in a finite-dimensional space and are exact.
An unknown potential on the edges does not change
the amplitudes of the pulses, so the graph can be recovered in its presence as well (Proposition~\ref{Prop potential}).
\item[(G2)] The hidden vertices are found by building the unknown part of the graph in layers. The arrival times show which pulses depend
only on the layers already built, so every choice is tested as soon as the pulses return from it.
\item[(G3)] All solutions are found. Their structure is described in Section~\ref{sec solutions}: they correspond to
systems of vectors in one space (Theorem~\ref{Th criterion}). Two sources of non-uniqueness are described: the gluing of points at which all
waves are equal (Proposition~\ref{Prop gluing}) and the switching of a part of the graph (Propositions~\ref{Prop switching} and~\ref{Prop simple}). Both of them also
occur for simple graphs. The number of solutions can be very large, even in the class of simple graphs (Proposition~\ref{Prop blocks}).
\item[(G4)] The eikonal algebra is determined by the response, so it is not an additional datum. It contains the arrival times but not the amplitudes. By itself it does not determine
the graph: for every graph with commensurable lengths there are others, with shorter edges, which have the same algebra (Theorem~\ref{Th never}). Its value at the vertices gives the
space in which the reconstruction takes place and the distances (Proposition~\ref{Prop vertex fiber}). Together with the amplitudes it is sufficient.
\end{itemize}

\subsection{Outline of the procedure}\label{ssec brief}

\begin{figure}[h]
\centering
\begin{tikzpicture}[scale=1,
  bx/.style={draw,rounded corners=3pt,align=center,minimum height=1.05cm,font=\scriptsize,fill=black!4},
  ar/.style={-{Stealth[length=4pt]}}]
  \node[bx,text width=2.2cm] (d) at (0,0) {{\bf Data}\\ pulses $M_j$ at the times $(j+1)h$};
  \node[bx,text width=2.5cm] (s1) at (3.05,0) {{\bf Step 1}\\ space $\spc H_\Gamma$, operator $A$, first vertices};
  \node[bx,text width=2.2cm] (s2) at (6.1,0) {{\bf Step 2}\\ pass along single open edges};
  \node[bx,text width=2.2cm] (s3) at (8.95,0) {{\bf Step 3}\\ close by edges between found vertices};
  \node[bx,text width=2.3cm] (s4) at (11.75,0) {{\bf Step 4}\\ build the hidden part in layers};
  \node[bx,text width=2.7cm] (s5) at (8.95,-2.0) {{\bf Result}\\ all graphs with the given response};
  \draw[ar] (d)--(s1); \draw[ar] (s1)--(s2); \draw[ar] (s2)--(s3); \draw[ar] (s3)--(s4);
  \draw[ar] (s4) |- (s5); \draw[ar] (s3)--node[right]{one graph}(s5); \draw[ar] (s2) |- (s5);
  \draw[ar,dashed] (s4.north east) to[out=60,in=120,looseness=3.2] node[above]{next layer, if the pulses agree} (s4.north west);
\end{tikzpicture}
\caption{Scheme of the procedure.}\label{Fig flow}
\end{figure}
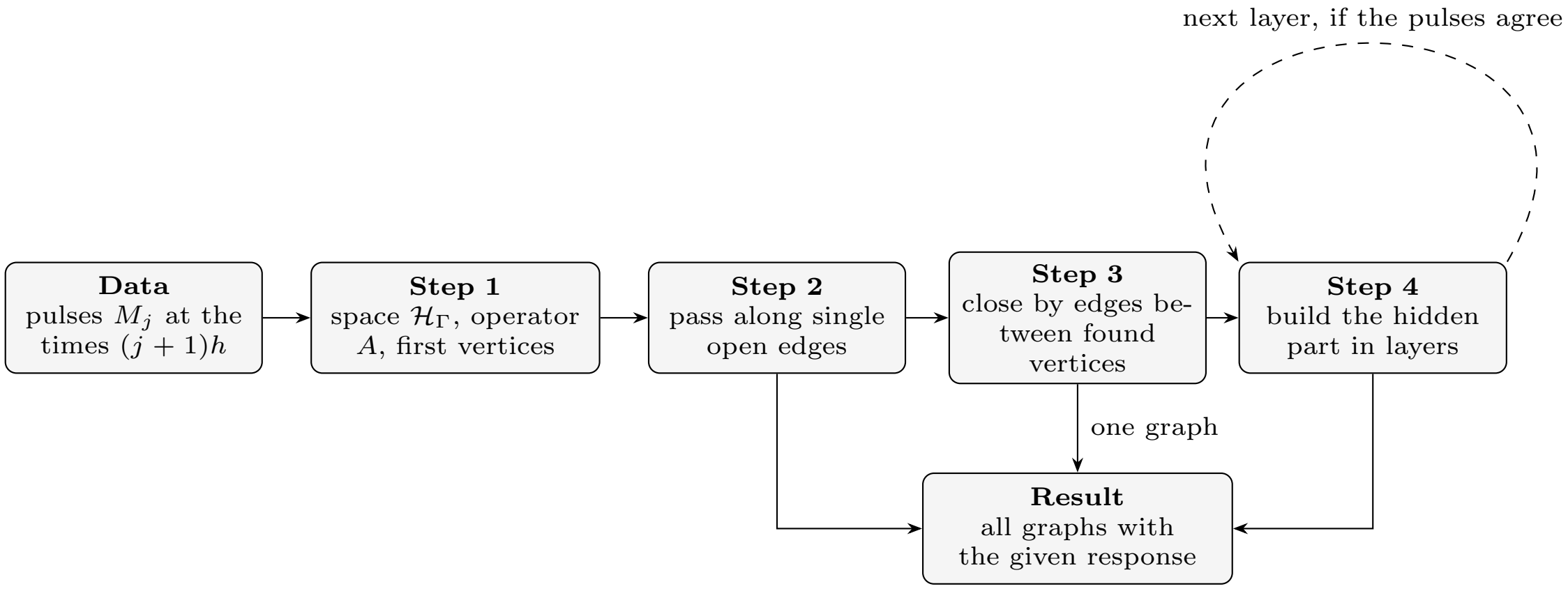

Figure~\ref{Fig flow} shows the scheme. We subdivide every edge into edges of length $h$ and regard the points of subdivision as vertices of valence two. To every vertex
$v$ there corresponds a vector $a_v$ in the space $\spc H_\Gamma$ of the values which the waves sent from the boundary can take at the vertices, namely the
functional ``value of the wave at $v$''. If $A$ is the operator of the random walk, i.e., of the averaging over the neighbors, then
$$
\|a_v\|^2\leqslant\frac1{\text{valence of }v},\qquad
(\text{valence of }v)\cdot Aa_v=\text{the sum of the vectors of the neighbors of }v .
$$
The space $\spc H_\Gamma$, the operator $A$ and the vectors of the vertices next to the boundary are computed from the
response. For these vertices the first formula is an equality, so it gives their valences. The second formula is an equation for the unknown neighbors. If only one edge
leads from a known vertex to an unknown one, the equation gives the vector of the latter, and the first formula is an equality for it as well. If there are several such
edges, only the sum of the vectors is known, and it has to be decomposed into its terms. This is done layer by layer, with the help of the arrival times.

The computations use only the pulses. The eikonal algebra explains where the space $\spc H_\Gamma$ comes from (Section~\ref{ssec vertex fiber}) and which
pulses belong to which layer (Section~\ref{ssec step layers}).

\bul{Organization of the paper.} Section~\ref{sec data} describes the data. Section~\ref{sec algebra} introduces the eikonals and their
algebra and shows what they contain. In Section~\ref{sec vertex space} the space of the vertices is found from the
data. Section~\ref{sec procedure} presents the procedure step by step, with the example of Figure~\ref{Fig example}. In
Section~\ref{sec correctness} Theorem~\ref{Th main} is proved and special classes of graphs are considered. Section~\ref{sec
solutions} describes the set of all solutions, and Section~\ref{sec computations} presents computations. Section~\ref{sec
discussion} discusses the limitations of the method and open questions. No knowledge of eikonal algebras or of the boundary control method is assumed. A list of notation is given in Appendix~\ref{sec notation}.

\section{The boundary data}\label{sec data}

\subsection{The graph, the waves and the response}\label{ssec waves}

Let $\Omega$ be a compact connected metric graph. Its vertices of valence (degree) one form the {\it boundary}
$\Gamma\neq\varnothing$; the other vertices, of valence $\geqslant3$, are called interior. Loops and parallel edges are
allowed. We assume that $\Omega$ is not a single edge. The waves in $\Omega$ are described by the
problem
\begin{align}
& u_{tt}-u_{xx}=0 && \text{on the edges},\ t>0;\notag\\
& u(\cdot,t)\ \text{is continuous},\quad \textstyle\sum_{e\ni v}\partial_eu(v,t)=0
&& \text{at the interior vertices}\ v;\label{Eq system}\\
& u|_{t=0}=u_t|_{t=0}=0,\qquad u=f && \text{on}\ \Gamma\times[0,\infty),\notag
\end{align}
where $\partial_e$ is the derivative along the edge $e$ in the direction from $v$ (a loop at $v$ contributes two terms), and $f=\{f_\gamma(t)\}$ is the
{\it control}. The second line contains the Kirchhoff conditions, also called standard or natural conditions. The solution is denoted by $u^f$. At every
$\gamma\in\Gamma$ we observe the derivative of the wave along the boundary edge:
$$
(Rf)_\gamma(t):=\partial_eu^f(\gamma,t),\qquad \gamma\in\Gamma .
$$
The operator $R$ is the {\it response operator} of $\Omega$ (the dynamical Dirichlet-to-Neumann map), and the {\it response on the interval} $(0,\tau]$ is
the restriction of $R$ to the times $t\leqslant\tau$. These are the data of the inverse problem. Taking the
Laplace transform of $R$ we obtain the Titchmarsh--Weyl matrix $\mathbf M(\lambda)$, and if half-lines are attached to $\Gamma$, the scattering
matrix is expressed in terms of $\mathbf M(\lambda)$ \cite[Theorem~18.22 and Sect.~19.3]{Kurasov_book}; so the response for all times, $\mathbf M(\lambda)$ and the
scattering matrix are equivalent data. We use the response, since it shows which information is available at every moment of time.

\subsection{Subdivision into edges of length $h$}\label{ssec division}

Let $\Omega\in\mathcal G_h$, i.e., let all edge lengths of $\Omega$ lie in $h\mathbb N$. We subdivide every edge into edges of length $h$ by new vertices of valence two.
The Kirchhoff condition at such a vertex means that $u$ and $u_x$ are continuous, so the subdivision does not affect the waves. {\it From now on, vertices and edges are
those of the subdivided graph.} Let $V$ be the set of its interior vertices, those of valence two included. For
$v,w\in V$ and $\gamma\in\Gamma$ we write
\begin{itemize}
\item[] $\nu_v$ for the valence of $v$, $\nu_v\geqslant2$;
\item[] $m_{vw}$ for the number of edges between $v$ and $w$, $m_{vv}$ being twice the number of loops at $v$;
\item[] $v(\gamma)$ for the vertex joined to $\gamma$.
\end{itemize}
Then
\begin{equation}\label{Eq valence}
\nu_v=\sum_{w\in V}m_{vw}+\#\{\gamma\in\Gamma\,|\,\,v(\gamma)=v\}.
\end{equation}
The subdivided graph is given by the numbers $m_{vw}$ and the map $\gamma\mapsto v(\gamma)$, and $\Omega$ is
obtained from it by suppressing the vertices of valence two. Thus the numbers $m_{vw}$ and the vertices $v(\gamma)$ are the unknowns of the problem. The distances $d(\cdot,\cdot)$ are
measured by the number of edges.

\subsection{The pulses}\label{ssec pulses}

On the edge between $\gamma$ and $v(\gamma)$, with the coordinate $x$ measured from $\gamma$, the wave is the sum of an outgoing and
an incoming one,
\begin{equation}\label{Eq in out}
u^f(x,t)=g_\gamma(t-x)+k_\gamma(t+x),\quad 0\leqslant x\leqslant h,\qquad g_\gamma+k_\gamma=f_\gamma,\qquad (Rf)_\gamma=-f'_\gamma+2k'_\gamma .
\end{equation}
Thus observing $Rf$ is equivalent to observing the incoming wave
$k_\gamma(t)=\frac12\big(f_\gamma(t)+\int_0^t(Rf)_\gamma\,ds\big)$.

A pulse running along an edge towards a vertex $v\in V$ is split there. By the Kirchhoff conditions it passes to each of the other
edges with the transmission coefficient $\frac2{\nu_v}$ and is reflected with the coefficient $\frac2{\nu_v}-1$; at $\Gamma$ it is
reflected with the coefficient $-1$. All this takes place at times which are multiples of $h$. Hence
\begin{equation}\label{Eq pulses}
k_{\gamma'}(t)=\sum_{j\geqslant0}\sum_{\gamma\in\Gamma}M_j(\gamma',\gamma)\,f_\gamma\big(t-(j+1)h\big),
\end{equation}
where $M_j(\gamma',\gamma)$ is the amplitude of the pulse which arrives at $\gamma'$ at time $(j+1)h$ if a unit pulse
was sent from $\gamma$ at time $0$. It is the sum over the walks of $j+1$ edges from $\gamma$ to $\gamma'$ of the products of
the coefficients at the vertices passed. Therefore for the class $\mathcal G_h$ the response on $(0,(n+1)h]$ is equivalent to the
finite list of symmetric matrices
$$
M_0,M_1,\dots,M_n,\qquad M_0=0,
$$
with rational entries. (They are symmetric, since every walk can be traversed in the opposite direction.) This list is the input of the procedure.

\bul{Main example.} For the graph in Figure~\ref{Fig example} with $h=1$ the first pulses are

\begin{center}
\footnotesize
\renewcommand{\arraystretch}{1.3}
\begin{tabular}{|l|c|c|c|c|c|c|c|c|}
\hline
time $j+1$ & 2 & 3 & 4 & 5 & 6 & 7 & 8 & 9\\
\hline
$M_j(\gamma_1,\gamma_1)$ & $-\frac12$ & $0$ & $-\frac13$ & $0$ & $-\frac{25}{72}$ & $\frac16$ & $-\frac{175}{432}$ & $\frac1{12}$\\
$M_j(\gamma_2,\gamma_1)$ & $0$ & $0$ & $\frac14$ & $\frac16$ & $\frac5{24}$ & $\frac7{36}$ & $\frac{19}{72}$ & $\frac{11}{108}$\\
$M_j(\gamma_3,\gamma_1)$ & $0$ & $0$ & $0$ & $\frac16$ & $0$ & $\frac{41}{72}$ & $\frac16$ & $\frac{19}{54}$\\
$M_j(\gamma_2,\gamma_2)$ & $-\frac12$ & $0$ & $-\frac14$ & $0$ & $-\frac13$ & $\frac16$ & $-\frac{77}{144}$ & $\frac5{18}$\\
$M_j(\gamma_3,\gamma_2)$ & $0$ & $0$ & $0$ & $\frac14$ & $\frac16$ & $\frac13$ & $\frac19$ & $\frac29$\\
$M_j(\gamma_3,\gamma_3)$ & $-\frac12$ & $0$ & $-\frac14$ & $0$ & $-\frac5{24}$ & $0$ & $-\frac{47}{144}$ & $\frac16$\\
\hline
\end{tabular}
\end{center}

\noindent Some of these numbers have a direct interpretation. The first pulse returns to $\gamma_1$ at time $2$ with amplitude
$\frac2\nu-1=-\frac12$, so the vertex next to $\gamma_1$ has valence $4$. The first pulse from $\gamma_1$ to $\gamma_2$ arrives at time $4$ with amplitude
$\frac14=\frac24\cdot1\cdot\frac24$, the product of the transmission coefficients at $x_1$, at the midpoint of the edge $x_1x_2$ and at $x_2$. However, the pulse
$\frac5{24}$ at time $6$ is already a sum over many walks, and its amplitude does not show which ones. The aim of the procedure is to separate them.

\section{The eikonals and their algebra}\label{sec algebra}

The amplitudes $M_j$ mix the contributions of different walks. The other information contained in the response is the
order in which the parts of the graph are reached by the waves. It is described by the
eikonals. In this section we define them, compute them for commensurable lengths, and show which information they contain.

\subsection{Reachable sets and eikonals}\label{ssec eikonals}

Let $\gamma\in\Gamma$ and $s>0$. The set of the waves which can be created in $\Omega$ up to time $s$ by controls acting only at $\gamma$,
$$
\spc U^s_\gamma:=\{u^f(\cdot,s)\,|\,\,f_{\gamma'}=0\ \text{for}\ \gamma'\neq\gamma\}\subset L_2(\Omega),
$$
is called {\it reachable}. This set grows with $s$. Let $P^s_\gamma$ be the orthogonal projector onto its closure. The {\it eikonal} of $\gamma$ is the operator
\begin{equation}\label{Eq eikonal}
E_\gamma:=\int_0^T(s+1)\,dP_\gamma^s ,
\end{equation}
where $T$ is a sufficiently large time (the term $1$ is added, as in \cite{BK_2026,Kaplun_2021}, so that the waves arriving at once can be distinguished from those
which never arrive).

The meaning of $E_\gamma$ is seen from a simple case. If instead of a graph we take a segment controlled at one
end, then $\spc U^s_\gamma$ is dense in the set of all functions supported within the distance $s$ from $\gamma$, and $E_\gamma$ is the multiplication by the function
${\rm dist}(\gamma,x)+1$. The same is true on a Riemannian manifold, if the controls act on open parts $\sigma$ of the boundary instead of the points $\gamma$. The
{\it eikonal algebra}
$$
\mathfrak E(\Omega):=\text{the $C^*$-algebra generated by $E_\gamma$, $\gamma\in\Gamma$},
$$
is then the algebra of continuous functions, and the points of the
manifold are found as its characters, with the distances to the parts $\sigma$ as coordinates
\cite[Sect.~1.6]{Bel_UMN}. On a graph the waves from $\gamma$ behind a branching vertex do not exhaust the functions supported in the region reached: their values on
different edges are
related. Therefore, in general, the projectors $P_\gamma^s$ for different $\gamma$ do not commute, and the algebra is not commutative
\cite{Belishev_Kaplun_2022,Belishev_Wada_2015} (if $|\Gamma|=1$, it has one generator and is commutative).

\bul{The response determines the eikonals.} Let $f$, $g$ be two smooth controls vanishing near $t=0$, and
$\beta(s,t):=(u^f(\cdot,s),u^g(\cdot,t))_{L_2(\Omega)}$. Integrating by parts on every edge and using the Kirchhoff conditions we obtain
\begin{equation}\label{Eq Blag}
\beta_{ss}-\beta_{tt}=\sum_{\gamma\in\Gamma}\big[f_\gamma(s)(Rg)_\gamma(t)-(Rf)_\gamma(s)g_\gamma(t)\big],\qquad
\beta|_{s=0}=\beta_s|_{s=0}=0 .
\end{equation}
Thus the inner products of waves are found from $R$ by d'Alembert's formula, although the waves
themselves are not observed. This is the basic fact of the boundary control method \cite{Bel_IP2007}. The spaces
$\spc U^s_\gamma$ and their mutual positions, and hence the operators $E_\gamma$, are determined
by $R$ up to a unitary map.

\subsection{Commensurable lengths: the fibers}\label{ssec fibers}

For commensurable lengths the construction becomes finite-dimensional.

\bul{Directed edges.} Let $\Omega\in\mathcal G_h$, and let $B$ be the set of directed edges of the subdivided graph; $|B|=2|\Omega|/h$. For $b\in B$ let $\bar b$ be
the reversed edge, and let ${\rm Out}(v)$ be the set of directed edges starting at $v$. In the space $\ell_2(B)$ with the
basis $\{e_b\}$ put
$$
Je_b:=e_{\bar b},\qquad Q:=\bigoplus_vS_v,\qquad U:=QJ,
$$
where $S_v$ acts on ${\rm span}\{e_b\,|\,\,b\in{\rm Out}(v)\}$ as the scattering matrix of the vertex:
$\frac2{\nu_v}\mathbf 1\mathbf 1^\top-I$ for $v\in V$ and $-1$ for $v\in\Gamma$. Let $e_\gamma:=e_{b_\gamma}$, where $b_\gamma$ is the edge starting at $\gamma$.

\begin{lemma}\label{L involutions}
The operators $J$ and $Q$ are symmetric orthogonal involutions, $U$ is orthogonal, $JUJ=U^{-1}$ and $Qe_\gamma=-e_\gamma$.
\end{lemma}
\begin{proof}
The matrix $S_v$ is symmetric, and $S_v^2=\frac4{\nu_v^2}\nu_v\mathbf 1\mathbf 1^\top-\frac4{\nu_v}\mathbf 1\mathbf 1^\top+I=I$. Further,
$JUJ=JQ=(QJ)^{-1}$.
\end{proof}

\noindent If a wave comes to the vertices along the edges $\bar b$ with the amplitudes $\mathfrak a_{\bar b}$, it leaves them along the edges $b$ with the amplitudes $(U\mathfrak a)_b$. Hence,
if a unit pulse is sent from $\gamma$ at time $0$, then $U^ke_\gamma$ is the vector of the amplitudes at time $kh$, and
\begin{equation}\label{Eq pulses U}
M_j(\gamma',\gamma)=\langle U^je_\gamma,Je_{\gamma'}\rangle .
\end{equation}
For a control $f$ at $\gamma$ the amplitude of the wave entering $b$ at time $s$ is the $b$-th coordinate of
$\mathfrak a(s)=\sum_{k\geqslant0}f(s-kh)U^ke_\gamma$, where $f:=0$ on $(-\infty,0)$. Hence at the point $p_b(r)$ of the edge $b$, at the
distance $r$ from its beginning,
\begin{equation}\label{Eq field}
u^f(p_b(r),t)=\mathfrak a_b(t-r)+\mathfrak a_{\bar b}(t-h+r),\qquad 0\leqslant r\leqslant h .
\end{equation}

\bul{Fibers.} For a given $r\in(0,\frac h2)$ consider all points of $\Omega$ at the distance $r$ from the vertices, i.e., $p_b(r)$, $b\in B$ (Figure~\ref{Fig
fiber}). As $r$ runs over $(0,\frac h2)$, these points cover $\Omega$ except the vertices and the midpoints of the edges. Therefore a function $y$ on
$\Omega$ can be identified with the family of vectors
\begin{equation}\label{Eq fiber map}
y(r):=\sum_{b\in B}y(p_b(r))e_b\in\ell_2(B),\qquad 0<r<\tfrac h2 ,
\end{equation}
and $L_2(\Omega)=L_2\big((0,\frac h2);\ell_2(B)\big)$. We call $\ell_2(B)$ with the parameter $r$ the {\it fiber over} $r$. A pulse sent from $\gamma$ at time $0$ arrives at the
points of one fiber only at the times
$$
t_{2k}(r):=kh+r,\qquad t_{2k+1}(r):=(k+1)h-r,\qquad k=0,1,\dots,
$$
from the beginning of the edge and from its end, respectively, and $t_0(r)<t_1(r)<t_2(r)<\dots$. The corresponding vectors are the {\it generators}
$$
w_{\gamma,2k}:=U^ke_\gamma,\qquad w_{\gamma,2k+1}:=JU^ke_\gamma .
$$

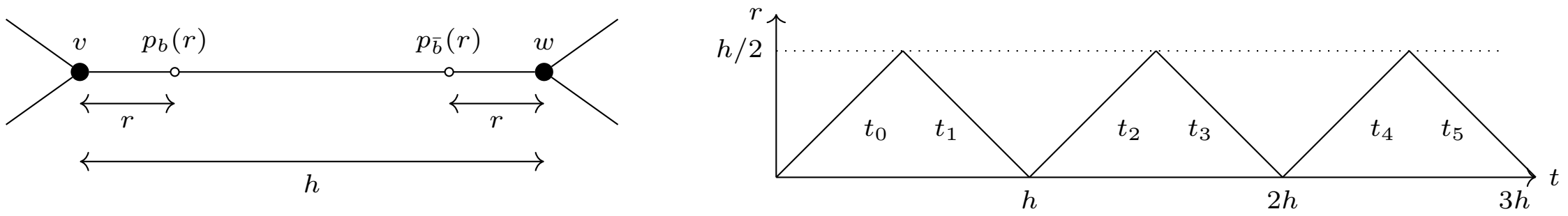
\begin{figure}[h]
\centering
\begin{tikzpicture}[scale=1]
  \node[xv,label=above:$v$] (a) at (0,0) {}; \node[xv,label=above:$w$] (b) at (4.4,0) {};
  \draw (a)--(b); \draw (a)--(-0.7,0.5) (a)--(-0.7,-0.5) (b)--(5.1,0.5) (b)--(5.1,-0.5);
  \node[pv,label=above:$p_b(r)$] at (0.9,0) {}; \node[pv,label=above:$p_{\bar b}(r)$] at (3.5,0) {};
  \draw[<->] (0,-0.3)--node[below]{$r$}(0.9,-0.3); \draw[<->] (3.5,-0.3)--node[below]{$r$}(4.4,-0.3);
  \draw[<->] (0,-0.85)--node[below]{$h$}(4.4,-0.85);
  \begin{scope}[xshift=6.6cm,yshift=-1cm]
    \draw[->] (0,0)--(7.2,0) node[right]{$t$}; \draw[->] (0,0)--(0,1.55) node[left]{$r$};
    \draw[dotted] (0,1.2)--(6.9,1.2); \node[left] at (0,1.2) {$h/2$};
    \foreach \k in {0,1,2} { \draw (2.4*\k,0)--(2.4*\k+1.2,1.2); \draw (2.4*\k+1.2,1.2)--(2.4*\k+2.4,0); }
    \node[below] at (2.4,0) {$h$}; \node[below] at (4.8,0) {$2h$}; \node[below] at (7.0,0) {$3h$};
    \node at (0.95,0.45) {$t_0$}; \node at (1.62,0.45) {$t_1$}; \node at (3.35,0.45) {$t_2$}; \node at (4.02,0.45) {$t_3$};
    \node at (5.75,0.45) {$t_4$}; \node at (6.42,0.45) {$t_5$};
  \end{scope}
\end{tikzpicture}
\caption{Left: the points of the fiber over $r$ on one edge. Right: the arrival times $t_n(r)$. At $r=0$, i.e., at the vertices, the times $t_{2k-1}$
and $t_{2k}$ coincide.}\label{Fig fiber}
\end{figure}

\begin{propos}\label{Prop fibers}
Let $\spc V_\gamma(n):={\rm span}\{w_{\gamma,i}\,|\,\,i\leqslant n\}$, $\spc V_\gamma(-1):=0$, and let $P_{\gamma,n}$ be the projector onto
$\spc V_\gamma(n)\ominus \spc V_\gamma(n-1)$. In the fiber over $r$ the reachable set $\spc U_\gamma^s$ is the span of the generators
$w_{\gamma,n}$ with $t_n(r)<s$, and the eikonal is the matrix
\begin{equation}\label{Eq eikonal fiber}
E_\gamma(r)=\sum_n\big(t_n(r)+1\big)P_{\gamma,n} .
\end{equation}
\end{propos}
\begin{proof}
By (\ref{Eq field}) and the definition of $\mathfrak a$ the function $u^f(\cdot,s)$ is given in the fiber over $r$ by the vector $\sum_nf(s-t_n(r))\,w_{\gamma,n}$. For different pairs $(n,r)$ the
numbers $t_n(r)$ are distinct. Hence the coefficients of the generators with $t_n(r)<s$ can be prescribed as arbitrary functions of $r$. This gives
the first claim. The projector onto the fiber of $\spc U_\gamma^s$ changes at $s=t_n(r)$ by $P_{\gamma,n}$, which gives
the second.
\end{proof}

\noindent If $\spc V_\gamma(n+1)=\spc V_\gamma(n)$ for some $n$, then this space is invariant under $J$ and $Q$, because $J$ exchanges $w_{\gamma,2k}$ and
$w_{\gamma,2k+1}$, $Q$ exchanges $w_{\gamma,2k+1}$ and $w_{\gamma,2k+2}$, and $Qw_{\gamma,0}=-w_{\gamma,0}$. Hence the dimension of $\spc V_\gamma(n)$ grows
by one until $\spc V_\gamma(n)$ becomes the smallest space $\spc K_\gamma\ni e_\gamma$ invariant under $J$ and $Q$. Since $\dim \spc K_\gamma\leqslant|B|=2|\Omega|/h$, this happens no
later than at time $|\Omega|$, and we take $T>|\Omega|$ in (\ref{Eq eikonal}). Put $\spc K:=\sum_\gamma \spc K_\gamma\subset\ell_2(B)$.

\bul{The eikonals from the pulses.} For the graphs in $\mathcal G_h$ formula (\ref{Eq Blag}) takes a simple form.

\begin{propos}\label{Prop Gram}
The inner products of the generators are given by the pulses: for $i,k\geqslant0$
$$
\langle w_{\gamma,2i+1},w_{\gamma',2k}\rangle=M_{i+k}(\gamma',\gamma),\qquad
\langle w_{\gamma,2i},w_{\gamma',2k}\rangle=\langle w_{\gamma,2i+1},w_{\gamma',2k+1}\rangle=
\begin{cases}\delta_{\gamma\gamma'},&i=k,\\ -M_{|i-k|-1}(\gamma',\gamma),&i\neq k.\end{cases}
$$
Consequently, the response determines the vectors $w_{\gamma,n}$, and with them all matrices $E_\gamma(r)$, up to an orthogonal map of $\spc K$.
\end{propos}
\begin{proof}
By Lemma~\ref{L involutions}, $\langle JU^ie_\gamma,U^ke_{\gamma'}\rangle=\langle U^{-i}Je_\gamma,U^ke_{\gamma'}\rangle=\langle
Je_\gamma,U^{i+k}e_{\gamma'}\rangle$, which is $M_{i+k}(\gamma,\gamma')=M_{i+k}(\gamma',\gamma)$. For $n=i-k\geqslant1$,
$\langle U^ie_\gamma,U^ke_{\gamma'}\rangle=\langle QJU^{n-1}e_\gamma,e_{\gamma'}\rangle=-\langle U^{n-1}e_\gamma,Je_{\gamma'}\rangle=-M_{n-1}(\gamma',\gamma)$. The
rest follows from the symmetry of the pulses and of $J$.
\end{proof}

\subsection{Information contained in the algebra}\label{ssec contains}

The elements of $\mathfrak E(\Omega)$ are matrix functions of $r\in[0,\frac h2]$, namely the polynomials in the functions $E_\gamma(r)$ and their uniform limits. By (\ref{Eq
eikonal fiber}) the algebra contains the arrival times $t_n(r)$, as the eigenvalues of $E_\gamma(r)$, and the projectors $P_{\gamma,n}$, as its spectral projectors for
$0<r<\frac h2$, i.e., the
mutual positions of the spaces $\spc V_\gamma(n)$ for different $\gamma$. In particular, it contains the distances between the boundary vertices $\gamma\neq\gamma'$:
{\it the reachable sets $\spc U_\gamma^s$ and $\spc U_{\gamma'}^{s'}$ are orthogonal if and only if $s+s'\leqslant h\,d(\gamma,\gamma')$}. Indeed,
for such $s,s'$ the regions reached do not intersect. If $s+s'$ is larger, there are generators with $\langle w_{\gamma,2i+1},w_{\gamma',2k}\rangle=M_{i+k}(\gamma',\gamma)$, $i+k+1=d(\gamma,\gamma')$, which
have already arrived (or the same with $\gamma$ and $\gamma'$ exchanged), and this first pulse is positive. If the graph is known to be a tree, these distances determine
it (this was proved by E.~A.~Smolenskii, see \cite{Zaretskii}), and it can be constructed from them \cite{Buneman,Zaretskii}.

However, the algebra contains only the {\it spaces} $\spc V_\gamma(n)$ and not the generators, i.e., the arrival times of the waves but not their amplitudes. To
make this precise, we say that two graphs with the same boundary have {\it the same eikonal algebra} if there is an isomorphism of the
algebras which takes $E_\gamma$ to the eikonal of the same $\gamma$ in the other graph for all $\gamma\in\Gamma$.

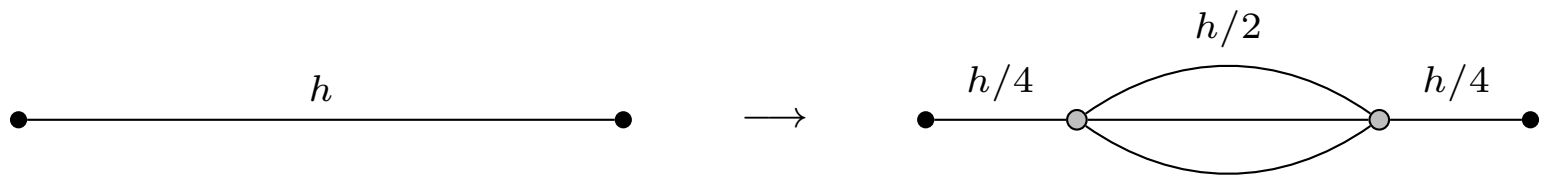
\begin{figure}[h]
\centering
\begin{tikzpicture}[scale=1,
  dv/.style={circle,draw=black,fill=black,inner sep=1pt},
  iv/.style={circle,draw=black,fill=black!25,inner sep=1.3pt}]
  \node[dv] (a) at (0,0) {}; \node[dv] (b) at (4,0) {};
  \draw (a)--node[above]{$h$}(b);
  \node at (5,0) {$\longrightarrow$};
  \begin{scope}[xshift=6cm]
    \node[dv] (a) at (0,0) {}; \node[iv] (m) at (1,0) {};
    \node[iv] (n) at (3,0) {}; \node[dv] (b) at (4,0) {};
    \draw (a)--node[above]{$h/4$}(m) (n)--node[above]{$h/4$}(b);
    \draw (m) to[bend left=35] node[above]{$h/2$} (n);
    \draw (m)--(n); \draw (m) to[bend right=35] (n);
  \end{scope}
\end{tikzpicture}
\caption{One edge of the subdivided graph $\Omega$ and the corresponding part of $\Omega_p$ for $p=3$.}\label{Fig never}
\end{figure}

\begin{theorem}\label{Th never}
Let $\Omega\in\mathcal G_h$, $p\geqslant2$, and let $\Omega_p$ be the graph obtained from $\Omega$ by replacing the middle half of every edge of length $h$ of the
subdivided graph by $p$ parallel edges of length $h/2$ (Figure~\ref{Fig never}). Then $\Omega_p$ with the Kirchhoff conditions has the same eikonal algebra as $\Omega$
and a different response, and the responses for different $p$ are different.
\end{theorem}

\noindent The proof is given in Appendix~\ref{sec proof never}. Thus in the class of all graphs with commensurable lengths the eikonal algebra alone never determines the graph, not
even its response. (The edges of $\Omega_p$ have lengths $h/4$ and $h/2$, so $\Omega_p\in\mathcal G_{h/4}$. If all edge lengths of $\Omega$ are divisible by $4h$,
the theorem can be applied with the step $4h$, and then $\Omega_p\in\mathcal G_h$.) Hence the reconstruction has to use both kinds of data, the amplitudes and the times.
Both are contained in the list of the pulses: the entries of $M_j$ are amplitudes, and $(j+1)h$ is the
time of arrival. In the following sections they are used as follows.
\begin{itemize}
\item The value of the eikonal algebra at $r=0$, i.e., at the vertices, gives a space $\spc H_\Gamma$ in which every vertex is represented by a vector, and the distances from $\Gamma$ to
the vertices (Section~\ref{ssec vertex fiber}). The pulses give the inner product in this space and the operator $A$ of the random walk (Section~\ref{ssec
moments}).
\item Every found vertex is a new source of waves with its own eikonal. The eikonals of the found vertices divide the
unknown part of the graph into layers and show, for every pulse, up to which layer it depends on the graph. The
amplitudes of the pulses then determine which vertices and edges the layer contains (Section~\ref{ssec step layers}).
\end{itemize}

\section{The space of the vertices}\label{sec vertex space}

{\it From now on $h=1$.} In this section we construct from the response a finite-dimensional Euclidean space in which the
vertices of the graph are represented by vectors and the edges by a single operator.

\subsection{Waves at the vertices}\label{ssec vertex space}

The values of a wave at the vertices satisfy a simple recurrence relation. Let $v\in V$ and let $\bar u(x,t)$ be the mean value of $u^f(\cdot,t)$ over
the points of the $\nu_v$ edges at $v$ which lie at the distance $x$ from $v$. Then $\bar u$ satisfies the wave equation for $0<x<1$, and by the Kirchhoff conditions
$\bar u_x(0,t)=0$, so it can be extended to $(-1,1)$ as an even solution. For such solutions
$\bar u(0,t+1)+\bar u(0,t-1)=\bar u(1,t)+\bar u(-1,t)=2\bar u(1,t)$, i.e.,
\begin{equation}\label{Eq rule}
u(v,t+1)+u(v,t-1)=2\cdot\big(\text{the mean value of $u(\cdot,t)$ over the neighbors of $v$}\big),
\end{equation}
where the neighbors are counted with the multiplicities $m_{vw}$, and $u(\gamma,t)=f_\gamma(t)$ at $\gamma\in\Gamma$. Thus at the vertices the passage from one unit of
time to the next is governed by the averaging over the neighbors, i.e., by the {\it random walk} on the vertices (for the spectrum see \cite{Below_1985}).

Let us write this in the space of functions on $V$. The averaging is a symmetric operator with respect to the inner product
$\sum_v\nu_vy(v)z(v)$. Let $\ell_2(V)$ be the space with this inner product, and let $A$ be the averaging in which the values at $\Gamma$ are
replaced by zeros, i.e., the transition operator of the random walk killed at $\Gamma$:
$$
(Ay)(v)=\frac1{\nu_v}\sum_{w\in V}m_{vw}\,y(w),\qquad \langle y,z\rangle=\sum_{v\in V}\nu_v\,y(v)z(v).
$$
Let $\alpha_v\in\ell_2(V)$ be the vector representing the value at $v$, $\langle y,\alpha_v\rangle=y(v)$, and let $c_\gamma:=\alpha_{v(\gamma)}$.

\begin{lemma}\label{L walk}
The vectors $\alpha_v$ are orthogonal,
\begin{equation}\label{Eq walk}
\|\alpha_v\|^2=\frac1{\nu_v},\qquad \nu_vA\alpha_v=\sum_{w\in V}m_{vw}\alpha_w ,\qquad m_{vw}=\nu_v\nu_w\langle A\alpha_v,\alpha_w\rangle ,
\end{equation}
and all eigenvalues of $A$ lie in $(-1,1)$.
\end{lemma}
\begin{proof}
The vector $\alpha_v$ is the function equal to $1/\nu_v$ at $v$ and to zero at the other vertices. This gives the first two claims, and
$(A\alpha_v)(w)=m_{vw}/(\nu_v\nu_w)$ gives the other two. Let $Ay=\lambda y$, $|\lambda|\geqslant1$, and let $|y|$ attain its maximum $m>0$ at $v$. Since
$|y(v)|\leqslant|(Ay)(v)|$, which is the modulus of a mean value of the numbers $y(w)$ and of zeros, all neighbors of
$v$ belong to $V$ and have $|y|=m$. Since $\Omega$ is connected, the same is true for all vertices, and there are no edges to $\Gamma$. This
contradicts $\Gamma\neq\varnothing$.
\end{proof}

\noindent The formulas (\ref{Eq walk}) are the basis of all that follows: {\it the length of the vector of a vertex gives its
valence, and the operator $A$ gives the edges}. Thus the graph is known as soon as the vectors of all vertices are known.

The control acts at the vertex $v(\gamma)$, so by (\ref{Eq rule}) the function $y_t$ of the values of $u^f$ at $V$ at time $t$ satisfies
$y_{t+1}+y_{t-1}=2Ay_t+2\sum_\gamma f_\gamma(t)c_\gamma$. Hence
\begin{equation}\label{Eq wave at vertices}
u^f(v,t)=2\sum_\gamma\sum_{j\geqslant0}f_\gamma(t-j-1)\,\langle p_j(A)c_\gamma,\alpha_v\rangle ,
\end{equation}
where $p_j$ are the Chebyshev polynomials of the second kind, $p_{-1}=0$, $p_0=1$, $p_{j+1}(x)=2xp_j(x)-p_{j-1}(x)$. Therefore
the functions on $V$ which can be produced by the controls form the space
$$
\spc H_\Gamma:={\rm span}\{A^jc_\gamma\,|\,\,\gamma\in\Gamma,\,j\geqslant0\}\subset\ell_2(V),\qquad N:=\dim \spc H_\Gamma\leqslant|V| .
$$
Only this part of $\ell_2(V)$ is accessible from the boundary. Let $P$ be the projector onto it; it commutes with $A$. Hence only the projection $a_v:=P\alpha_v$ of the
vector of a vertex is seen from the boundary: $\langle y,\alpha_v\rangle=\langle y,a_v\rangle$ for
$y\in \spc H_\Gamma$. By (\ref{Eq walk}) the projections satisfy the same equation $\nu_vAa_v=\sum_wm_{vw}a_w$, but $\|a_v\|^2\leqslant1/\nu_v$, with equality only if
$\alpha_v\in \spc H_\Gamma$. For the vertices $v(\gamma)$ this is the case, since $c_\gamma\in \spc H_\Gamma$; for other vertices it need not be the case (Section~\ref{ssec criterion}).

\subsection{From the pulses to the space}\label{ssec moments}

\begin{propos}\label{Prop moments}
The pulses satisfy, with $M_{-1}:=0$,
\begin{equation}\label{Eq moments}
2\langle p_{j-1}(A)c_\gamma,c_{\gamma'}\rangle=M_j(\gamma',\gamma)-M_{j-2}(\gamma',\gamma)
+\delta_{j1}\delta_{\gamma\gamma'},\qquad j\geqslant1 .
\end{equation}
\end{propos}
\begin{proof}
By (\ref{Eq in out}) for $x=1$ and $v=v(\gamma')$, $u^f(v,t-1)=g_{\gamma'}(t-2)+k_{\gamma'}(t)=f_{\gamma'}(t-2)-k_{\gamma'}(t-2)+k_{\gamma'}(t)$. Substitute
(\ref{Eq pulses}) and (\ref{Eq wave at vertices}) and compare the coefficients of $f_\gamma(t-j-1)$.
\end{proof}

\noindent These equations successively determine the {\it moments} $\mu_j(\gamma',\gamma):=\langle A^jc_\gamma,c_{\gamma'}\rangle$. For
example,
$$
\mu_0=\tfrac12(M_1+I),\qquad \mu_1=\tfrac14M_2,\qquad \mu_2=\tfrac18(M_3+I).
$$

\begin{corollary}\label{Cor data}
The response on $(0,2|\Omega|+1]$ determines the space $\spc H_\Gamma$ with the operator $A$ and the vectors $c_\gamma$ up to an orthogonal map. Conversely, these
objects determine the response for all times.
\end{corollary}
\begin{proof}
By (\ref{Eq moments}) the pulses $M_1,\dots,M_{n+1}$ are equivalent to the moments $\mu_0,\dots,\mu_n$. The inner products $\langle A^ic_\gamma,A^jc_{\gamma'}\rangle=\mu_{i+j}(\gamma',\gamma)$
are known. The dimension of the span of $A^ic_\gamma$, $i\leqslant k$, grows with $k$ until the span is invariant under $A$, i.e., equal to $\spc H_\Gamma$; let this happen at $k=k_*\leqslant N-1$. The fact
that the dimension does not grow from $k_*$ to $k_*+1$, the Gram matrix of a basis of vectors $A^ic_\gamma$ and the matrix of $A$ in it are found from the
moments of orders $\leqslant2k_*+2\leqslant2N$, i.e., from the pulses up to $M_{2N+1}$, which arrives at time $2N+2$. By (\ref{Eq valence}), $\sum_v\nu_v$ is the number of
directed edges starting at $V$, i.e., $2|\Omega|-|\Gamma|$. Since $\nu_v\geqslant2$, we have $2N\leqslant2|V|\leqslant2|\Omega|-|\Gamma|$, and so
$2N+2\leqslant2|\Omega|+1$. The converse follows from (\ref{Eq moments}).
\end{proof}

\noindent The corollary is constructive. A basis of $\spc H_\Gamma$ is chosen among the vectors $A^jc_\gamma$; every vector is a column of $N$ rational
numbers; the inner product is given by the Gram matrix of the basis, and $A$ by a matrix with rational entries. Hence all computations are exact. The total
length need not be known: the observation is continued until the dimension stops growing. In the theory of
linear systems this construction is called the minimal realization \cite{KalmanFalbArbib}. However, the realization is an abstract space, and it remains
to find in it the vectors of the vertices.

\subsection{The eikonal algebra at the vertices}\label{ssec vertex fiber}

The space $\spc H_\Gamma$ was found from the amplitudes. We now show that it also appears in the eikonal algebra, as a part of the fiber over $r=0$. The
vertices are special points for the algebra. Inside the edges, i.e., for $0<r<\frac12$, the arrival times $t_n(r)$ are
different, and the eikonal (\ref{Eq eikonal fiber}) has a separate eigenvalue for every generator. At $r=0$ the waves
arrive at a vertex along all its edges simultaneously, the times $t_{2k-1}(0)=t_{2k}(0)=k$ coincide, and the eigenvalues merge in pairs (Figure~\ref{Fig fiber}).

Every $y\in\ell_2(V)$ defines a vector in $\ell_2(B)$, whose coordinate at $b\in{\rm Out}(v)$ is $y(v)$ for $v\in V$ and $0$ for $v\in\Gamma$. This is an
isometry onto the space $\{x\,|\,\,Qx=x\}$, and we identify $\ell_2(V)$ with this space. Let $Q_\pm:=\frac12(I\pm Q)$; $Q_+$ is the projector onto it.

\begin{propos}\label{Prop vertex fiber}
{\rm(i)} At $r=0$ the eikonals commute with $Q$. Consequently, $\spc K=Q_+\spc K\oplus Q_-\spc K$, and both parts are invariant under the values
of the elements of $\mathfrak E(\Omega)$ at $r=0$.

{\rm(ii)} $Q_+\spc K=\spc H_\Gamma$, and in this space the eikonals are
$$
E^V_\gamma:=E_\gamma(0)|_{\spc H_\Gamma}=\sum_{k\geqslant1}(k+1)\,\Pi_{\gamma,k} ,
$$
where $\Pi_{\gamma,k}$ is the projector onto $\spc H_\gamma(k)\ominus \spc H_\gamma(k-1)$, $\spc H_\gamma(k):={\rm span}\{c_\gamma,Ac_\gamma,\dots,A^{k-1}c_\gamma\},\ \spc H_\gamma(0):=0$.

{\rm(iii)} The eikonals give the distances from the boundary to the vertices: for $v\in V$
$$
d(\gamma,v)=\min\{k\,|\,\,\Pi_{\gamma,k}a_v\neq0\}=1+\min\{j\,|\,\,\langle A^jc_\gamma,\alpha_v\rangle\neq0\}.
$$
\end{propos}
\begin{proof}
(i) By (\ref{Eq eikonal fiber}), $E_\gamma(0)=\sum_{k\geqslant0}(k+1)\big(P_{\gamma,2k-1}+P_{\gamma,2k}\big)$, $P_{\gamma,-1}:=0$, and the sum in the parentheses is
the projector onto $\spc V_\gamma(2k)\ominus \spc V_\gamma(2k-2)$. The space $\spc V_\gamma(2k)$ is spanned by $w_{\gamma,0}=e_\gamma$ with $Qe_\gamma=-e_\gamma$ and
by the pairs $w_{\gamma,2i-1}$, $w_{\gamma,2i}=Qw_{\gamma,2i-1}$, $i\leqslant k$. Hence it is invariant under $Q$, and $Q$ commutes with $E_\gamma(0)$.

(ii) Let $x_i:=Q_+w_{\gamma,2i-1}=Q_+w_{\gamma,2i}$, $i\geqslant1$; $Q_+w_{\gamma,0}=0$. We show that $x_i=p_{i-1}(A)c_\gamma$. The operator $Q_+J$ takes
the values of a function at the ends of the edges and replaces them by the mean value over the edges starting at the vertex, so
$Q_+J|_{\ell_2(V)}=A$; the vector $Je_\gamma$ is concentrated on the edge from $v(\gamma)$ to $\gamma$, so $x_1=Q_+Je_\gamma=\alpha_{v(\gamma)}=c_\gamma$. Since $Q=2Q_+-I$ and $w_{\gamma,2i}=Qw_{\gamma,2i-1}$,
we have $w_{\gamma,2i}=2x_i-w_{\gamma,2i-1}$. Applying $Q_+J$ and using $Jw_{\gamma,2i}=w_{\gamma,2i+1}$, $Jw_{\gamma,2i-1}=w_{\gamma,2i-2}$ we obtain
$x_{i+1}=2Ax_i-x_{i-1}$ with $x_0:=0$, which is the recurrence for $p_{i-1}(A)c_\gamma$. Hence $Q_+\spc V_\gamma(2k)=\spc H_\gamma(k)$. Since $\spc V_\gamma(2k)$ is
invariant under $Q$, the projector onto it is the sum of the projectors onto $Q_+\spc V_\gamma(2k)$ and $Q_-\spc V_\gamma(2k)$. This gives (ii).

(iii) We have $\Pi_{\gamma,i}a_v=0$ for all $i\leqslant k$ if and only if $\alpha_v\perp A^jc_\gamma$ for $j<k$. The number
$\langle A^jc_\gamma,\alpha_v\rangle$ is the sum over the walks in $V$ of $j$ edges from $v(\gamma)$ to $v$ of positive numbers. It is therefore zero for
$j<d(v(\gamma),v)$ and positive for $j=d(v(\gamma),v)=d(\gamma,v)-1$.
\end{proof}

\noindent Thus the two descriptions meet in the space $\spc H_\Gamma$. In the algebraic one it carries the representation of $\mathfrak E(\Omega)$
at the vertices, in which the eikonals $E^V_\gamma$ are the distance operators; in the dynamical one it is the space of the values of the waves at
the vertices with the operator of one time step. The algebra gives the spaces $\spc H_\gamma(k)$, and the pulses give the vectors $A^jc_\gamma$ in them. We call the numbers
$$
d(\gamma,v),\qquad\gamma\in\Gamma,
$$
the {\it eikonal coordinates} of the vertex $v$.

\subsection{The total length}\label{ssec length}

\begin{propos}\label{Prop length}
Let $\mathbf 1$ be the function equal to $1$ on $V$. Then
$$
\mathbf 1=(I-A)^{-1}\sum_{\gamma\in\Gamma}c_\gamma\in \spc H_\Gamma ,\qquad
\|\mathbf 1\|^2=\sum_{v\in V}\nu_v=2|\Omega|-|\Gamma| ,\qquad \langle\mathbf 1,\alpha_v\rangle=1 .
$$
In particular, all graphs in $\mathcal G_h$ with the same response have the same total length.
\end{propos}
\begin{proof}
By (\ref{Eq valence}), $(\mathbf 1-A\mathbf 1)(v)=\nu_v^{-1}\#\{\gamma\,|\,\,v(\gamma)=v\}$, i.e., $(I-A)\mathbf 1=\sum_\gamma c_\gamma$. By Lemma~\ref{L walk},
$I-A$ is invertible, and $\spc H_\Gamma$ is invariant under $A$. The formula for $\|\mathbf 1\|^2$ was obtained in the proof of Corollary~\ref{Cor data}, and $\langle\mathbf
1,\alpha_v\rangle=1$ by the definition of $\alpha_v$. Since $\mathbf 1$ is determined by the response, so is the total length.
\end{proof}

\noindent The vector $\mathbf 1$ will be used to count edges: if $z=\sum_vn_v\alpha_v$, then $\langle\mathbf 1,z\rangle=\sum_vn_v$.

\section{The reconstruction procedure}\label{sec procedure}

\begin{figure}[h]
\centering
\begin{tikzpicture}[scale=0.95]
  \begin{scope}
    \node[xv,label=below:$v$] (v) at (0,0) {}; \node[xv] (a) at (-0.9,0.6) {}; \node[xv] (b) at (-0.9,-0.6) {}; \node[pv,label=below:$w$] (w) at (1.3,0) {};
    \draw (a)--(v)--(b); \draw[very thick] (v)--(w); \draw[dashed] (w)--(1.9,0.45) (w)--(1.9,-0.45);
    \node at (0.4,-1.4) {Step 2: one open edge};
    \node at (0.4,-1.8) {$\alpha_w=z_v$};
  \end{scope}
  \begin{scope}[xshift=5.3cm]
    \node[xv,label=below:$v$] (v) at (0,0) {}; \node[xv,label=below:$w$] (w) at (2.4,0) {};
    \foreach \t in {0.2,0.4,0.6,0.8} {\node[pv] at (2.4*\t,{1.6*\t*(1-\t)}) {};}
    \draw[domain=0:1,samples=30] plot ({2.4*\x},{1.6*\x*(1-\x)}); \draw[domain=0:1,samples=30] plot ({2.4*\x},{-1.6*\x*(1-\x)});
    \foreach \t in {0.333,0.667} {\node[pv] at (2.4*\t,{-1.6*\t*(1-\t)}) {};}
    \draw (v)--(-0.6,0) (w)--(3.0,0);
    \node at (1.2,-1.4) {Step 3: edges between found vertices};
    \node at (1.2,-1.8) {the first pulse gives the shortest edge};
  \end{scope}
  \begin{scope}[xshift=11.2cm]
    \node[xv,label=left:$v$] (v) at (0,0.7) {}; \node[xv,label=left:$w$] (w) at (0,-0.7) {};
    \node[pv] (p) at (1,1.0) {}; \node[hv] (b) at (1,0) {}; \node[pv] (q) at (1,-1.0) {};
    \node[pv] (r) at (2,0.6) {}; \node[pv] (s) at (2,-0.6) {};
    \draw (v)--(p) (v)--(b) (w)--(b) (w)--(q) (p)--(r) (b)--(r) (b)--(s) (q)--(s);
    \draw[dashed] (r)--(2.7,0.6) (s)--(2.7,-0.6);
    \draw[dotted] (1,1.35)--(1,-1.3) (2,1.35)--(2,-1.3); \node[above] at (1,1.3) {$X_1$}; \node[above] at (2,1.3) {$X_2$};
    \node at (1.2,-1.8) {Step 4: the unknown part in layers};
  \end{scope}
\end{tikzpicture}
\caption{The steps of the procedure. Black: found vertices.}\label{Fig steps}
\end{figure}
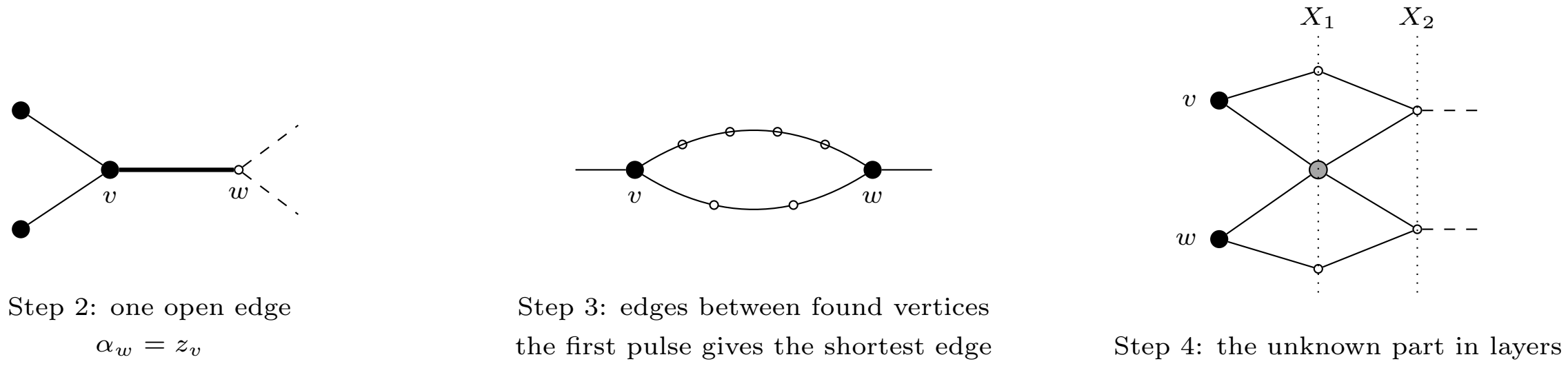

The input is the list of the pulses $M_0,M_1,\dots$ up to the time $2|\Omega|+1$. We say that a vertex $v\in V$ is {\it found} if its vector $\alpha_v$ lies in $\spc H_\Gamma$ and
is known. The scheme is as follows; its steps are illustrated in Figure~\ref{Fig steps}.

\begin{center}
\fbox{\parbox{0.93\textwidth}{\small
{\bf Step 1. The space.} From the pulses compute $\spc H_\Gamma$, $A$, $c_\gamma$, the vector $\mathbf 1$ and the total length. The vertices
next to the boundary are found: $\alpha_{v(\gamma)}=c_\gamma$.\\[3pt]
{\bf Step 2. Passing.} If a found vertex has exactly one open edge, i.e., one edge leading to a vertex not yet
found, the vertex at its other end is found. Repeat as long as possible. If
no open edges are left, the graph is found; stop.\\[3pt]
{\bf Step 3. Closing.} (Optional.) Try to explain all remaining pulses by edges which join the found vertices. If this is possible, a graph is found.\\[3pt]
{\bf Step 4. Layers.} Build the unknown part layer by layer around the found vertices:\\
\hspace*{1em}(a) choose the new vertices with their valences, using the pulses which pass $2j-1$ unknown points;\\
\hspace*{1em}(b) choose the edges between them, using the pulses which pass $2j$ unknown points;\\
\hspace*{1em}(c) if open edges remain, pass to the layer $j+1$; if there is no admissible choice, backtrack;\\
\hspace*{1em}(d) if no open edges remain, compare all pulses; if they agree, a graph is found.\\[3pt]
{\bf Output.} All graphs found in Step 4 (or the graph found in Step 2). Suppress the vertices of valence two.}}
\end{center}

\noindent In Step 4 all choices are considered one after another (a search with backtracking), so all graphs with the given response are found; if only one graph is
needed, one may stop at the first. Step 3 can be omitted; it gives a graph without any search if there are no hidden vertices.

\subsection{Step 1: the space and the first vertices}\label{ssec step space}

\bul{Description.} Compute the moments $\mu_j$ from the pulses by (\ref{Eq moments}). Choose a basis of $\spc H_\Gamma$ among the vectors $A^jc_\gamma$, and find
its Gram matrix and the matrix of $A$ (Corollary~\ref{Cor data}). Compute $\mathbf 1$ and $|\Omega|$ by Proposition~\ref{Prop length}. For the
found vertices $v,w$ (at the beginning, $v(\gamma)$, $\gamma\in\Gamma$; if $c_\gamma=c_{\gamma'}$, then $v(\gamma)=v(\gamma')$) compute
$$
\nu_v=\|\alpha_v\|^{-2},\qquad m_{vw}=\nu_v\nu_w\langle A\alpha_v,\alpha_w\rangle .
$$

\bul{Justification.} These formulas are contained in (\ref{Eq walk}).

\bul{Main example.} We have $\|c_{\gamma_i}\|^2=\frac12(1-\frac12)=\frac14$, so the vertices $x_1,x_2,x_3$ next to the boundary have valence $4$. The space $\spc H_\Gamma$ has
dimension $N=13$, with the basis $A^jc_{\gamma_i}$, $j\leqslant3$, $i=1,2,3$, and $A^4c_{\gamma_1}$. Further, $\|\mathbf 1\|^2=33=2|\Omega|-3$, so
$|\Omega|=18$. The eikonal coordinates of $x_1,x_2,x_3$ are $(1,3,4)$, $(3,1,4)$, $(4,4,1)$. Hence $d(x_1,x_2)=2$ and $d(x_1,x_3)=d(x_2,x_3)=3$; in particular, there are no edges
of length $1$ between the $x_i$.

\subsection{Step 2: passing along the edges}\label{ssec step passing}

Let $Y$ be the set of found vertices. For $v\in Y$ consider
\begin{equation}\label{Eq open}
z_v:=\nu_vA\alpha_v-\sum_{w\in Y}m_{vw}\alpha_w,\qquad o_v:=\langle\mathbf 1,z_v\rangle .
\end{equation}
These quantities are known. By (\ref{Eq walk}), $z_v=\sum_{w\notin Y}m_{vw}\alpha_w$ is the sum of the vectors of the neighbors which are not found,
and $o_v=\sum_{w\notin Y}m_{vw}$ is the number of edges leading to them. We call these edges {\it open}.

\bul{Description.} If $o_v=1$ for some $v\in Y$, then a new vertex $w$ is found, $\alpha_w=z_v$. Add it to $Y$,
compute $\nu_w=\|z_v\|^{-2}$ and the numbers $m_{wy}$, $y\in Y$, and repeat.

\bul{Justification.} If $o_v=1$, the sum $z_v=\sum_{w\notin Y}m_{vw}\alpha_w$ consists of the single vector $\alpha_w$.

\noindent In this way we pass every boundary edge up to its end, through its points of valence two, and then every tree attached to the rest of the
graph, as in leaf peeling \cite{AvdKur_2008,AvdMikhNur_2017}. However, nothing has to be removed or recalculated, since all vectors
lie in one space. If no open edges are left, all vertices are found and the numbers $m_{vw}$ give the graph.

\bul{Main example.} Each of the vertices $x_1,x_2,x_3$ has $o_{x_i}=3$ open edges. Hence Step 2 is not applicable, and $Y=\{x_1,x_2,x_3\}$.

\subsection{Pulses in the unknown part}\label{ssec unknown part}

Suppose that Step 2 is no longer applicable and that there are still open edges. Let $Y_o\subset Y$ be the set of
found vertices with open edges (we call them {\it open}), and $X:=V\setminus Y$ the
set of vertices which are not found. The number of these vertices is not known, but the sum of their valences is: by Proposition~\ref{Prop length},
$\nu(X):=\sum_{x\in X}\nu_x=\|\mathbf 1\|^2-\sum_{v\in Y}\nu_v$. Now the vertices of $Y_o$ play the role of
$\Gamma$: we use them as sources and observe the waves at them,
but only those which run through $X$. Let $P_X$ be the projector of $\spc H_\Gamma$ onto the orthogonal complement
of $\{\alpha_v\,|\,\,v\in Y\}$, and
\begin{equation}\label{Eq Phi}
A_X:=P_XAP_X,\qquad \Phi_{vw}(k):=\langle A_X^kz_v,z_w\rangle,\qquad v,w\in Y_o,\ k\geqslant0 .
\end{equation}
These numbers are computed in $\spc H_\Gamma$. They play for the unknown part the same role as the moments $\mu_k$ for the whole graph. For $x\in X$ put
$$
\psi_v^k(x):=\langle A_X^kz_v,\alpha_x\rangle .
$$

\begin{lemma}\label{L unknown}
For $x\in X$, $v,w\in Y_o$, $k\geqslant0$
\begin{equation}\label{Eq psi}
\nu_x\psi_v^0(x)=m_{vx},\qquad \nu_x\psi_v^{k+1}(x)=\sum_{y\in X}m_{xy}\psi_v^k(y).
\end{equation}
Therefore $\psi_v^k(x)$ is the sum over the walks $v,x_1,\dots,x_{k+1}=x$ with $x_1,\dots,x_{k+1}\in X$ of the products
$\frac1{\nu_{x_1}}\cdots\frac1{\nu_{x_{k+1}}}$, and $\Phi_{vw}(k)$ is the same sum over the walks from $v$ to $w$ with $k+1$ interior points, all of them in $X$.
\end{lemma}
\begin{proof}
Since $\alpha_v\in \spc H_\Gamma$ for $v\in Y$ and $\spc H_\Gamma$ is invariant under $A$, we may take in (\ref{Eq Phi}) for $P_X$ the projector of
$\ell_2(V)$ onto the span of $\alpha_x$, $x\in X$. For $\eta$ in this span we have by (\ref{Eq walk})
$$
\langle A_X\eta,\alpha_x\rangle=\langle \eta,A\alpha_x\rangle=\frac1{\nu_x}\sum_{x'\in X}m_{xx'}\langle \eta,\alpha_{x'}\rangle ,
$$
and
$\langle z_v,\alpha_x\rangle=m_{vx}/\nu_x$. This gives (\ref{Eq psi}) and the formula for $\psi_v^k$. Finally, $\Phi_{vw}(k)=\sum_xm_{wx}\psi_v^k(x)$.
\end{proof}

\subsection{Step 3: closing}\label{ssec step closing}

In this step we check whether the unknown part consists only of edges (chains of vertices of valence two) which join
the found vertices. A chain of length $\ell$ has $\ell-1$ interior points with the
factor $\frac12$ each. Hence, in this case, for $v\neq w$ the first nonzero number of the sequence
$$
F_{vw}(k):=2^{k+1}\Phi_{vw}(k),\qquad k=0,1,2,\dots
$$
has the index $\ell-2$, where $\ell$ is the length of the shortest chain between $v$ and $w$, and is equal to the number of such chains.

\bul{Description.} For every pair $v\neq w$ go through $\ell=2,3,\dots$; if $F_{vw}(\ell-2)\neq0$, add $F_{vw}(\ell-2)$ chains of length $\ell$ between $v$ and $w$ and
subtract their contribution from the sequences. One such chain contributes
$$
F_{vw}(k):\ (T_{\ell-1}^k)_{1,\ell-1},\qquad F_{vv}(k),\,F_{ww}(k):\ (T^k_{\ell-1})_{11},
$$
where $T_n$ is the adjacency matrix of the path with $n$ vertices. When all $F_{vw}$, $v\neq w$, are exhausted, find in the same way the loops from the remainder of
$F_{vv}$: a loop of length $\ell$ contributes
$2\big[(T_{\ell-1}^k)_{11}+(T_{\ell-1}^k)_{1,\ell-1}\big]$. If a number which is not a nonnegative integer appears, closing is impossible: there are hidden vertices. If
the numbers $F_{vw}(k)$ are exhausted for $k\leqslant2(N-|Y|)$, the chains and loops added have $\frac12\nu(X)$ interior points, and no open edges remain, a graph with
the given response is found (Lemma~\ref{L sound}).

\bul{Justification.} See the proof of Theorem~\ref{Th generated}, which also explains the order of the loops.

\bul{Example without hidden vertices.} Let $\Omega$ be the triangle $x_1x_2x_3$ with a boundary edge of length $1$ at every $x_i$ and the sides $|x_1x_2|=|x_2x_3|=2$, $|x_1x_3|=3$. Then
$F_{12}=(1,0,0,\dots)$, $F_{23}=(1,0,0,\dots)$, $F_{13}=(0,1,0,1,\dots)$, and we read off the three sides.

\bul{Main example.} Here
$$
F_{12}=(1,\tfrac23,0,\tfrac89,\dots),\qquad F_{13}=(0,\tfrac23,0,\tfrac{17}9,\dots),\qquad F_{23}=(0,1,\tfrac23,1,\dots).
$$
The first pulse between $x_1$ and $x_3$ passes two interior points and has $F_{13}(1)=\frac23$. This is not an integer, so there is
a hidden vertex between $x_1$ and $x_3$, and closing is impossible.

\subsection{Step 4: the layers}\label{ssec step layers}

This is the main step. If a found vertex $v$ has several open edges, only the sum $z_v$ of the vectors of the new neighbors is
known, and it can be decomposed into terms in different ways. We choose a decomposition and test it. Two questions arise: which numbers $\Phi_{vw}(k)$ can be used
for the test at a given moment, and what information they give. The first is answered by the arrival times, i.e., by the eikonals, the second by the amplitudes.

\bul{The layers.} Let $X_j$, $j\geqslant1$, be the set of those $x\in X$ for which the shortest walk from $Y_o$ to $x$ through $X$ has $j$ edges. Every open vertex $v$
is a source, and its eikonal in the unknown part is built from the spaces ${\rm span}\{A_X^iz_v\,|\,\,i<k\}$ in the same way as $E_\gamma^V$ from $\spc H_\gamma(k)$. By
Lemma~\ref{L unknown}, as in Proposition~\ref{Prop vertex fiber}\,(iii), the distance from $v$ to $x$ through $X$ is
$1+\min\{k\,|\,\,\psi_v^k(x)\neq0\}$. Thus the layers are given by the eikonals of the open vertices; $X_j$ consists of the vertices for which the smallest of these distances is $j$:
\begin{equation}\label{Eq layer times}
x\in X_j\quad\Longleftrightarrow\quad\psi_v^k(x)=0\ \text{ for all $v\in Y_o$, $k<j-1$, and }\ \psi_v^{j-1}(x)\neq0\ \text{ for some $v$}.
\end{equation}

\begin{propos}\label{Prop layers}
Let $j\geqslant1$ and $\psi_v:=\psi_v^{j-1}$. Then
\begin{align}
\Phi_{vw}(2j-2)&=\sum_{x\in X_1\cup\dots\cup X_j}\nu_x\,\psi_v(x)\psi_w(x) ,\label{Eq layer even}\\
\Phi_{vw}(2j-1)&=\sum_{x,y\in X_1\cup\dots\cup X_j}\psi_v(x)\,m_{xy}\,\psi_w(y) .\label{Eq layer odd}
\end{align}
The values $\psi_v(x)$ for $x\in X_i$, $i<j$, depend only on the layers $X_1,\dots,X_{j-1}$, and for $x\in X_j$
\begin{equation}\label{Eq source}
\nu_x\psi_v(x)=s_v(x):=\sum_{y\in X_{j-1}}m_{xy}\psi_v^{j-2}(y)\quad(j\geqslant2),\qquad
s_v(x):=m_{vx}\quad(j=1).
\end{equation}
\end{propos}
\begin{proof}
For $\eta,\zeta$ in the span of $\alpha_x$, $x\in X$, we have $\langle\eta,\zeta\rangle=\sum_x\nu_x\langle\eta,\alpha_x\rangle\langle\zeta,\alpha_x\rangle$ and, by (\ref{Eq walk}), $\langle
A_X\eta,\zeta\rangle=\sum_{x,y}\langle\eta,\alpha_x\rangle m_{xy}\langle\zeta,\alpha_y\rangle$. Put $\eta=A_X^{j-1}z_v$, $\zeta=A_X^{j-1}z_w$ and use that
$\psi_v^{j-1}=0$ outside $X_1\cup\dots\cup X_j$ by (\ref{Eq layer times}). The rest follows from (\ref{Eq psi}): the neighbors in $X_j$ of a vertex $x\in X_{j-1}$ do not
contribute to $\psi_v^{j-1}(x)$, since $\psi_v^{j-2}=0$ on $X_j$.
\end{proof}

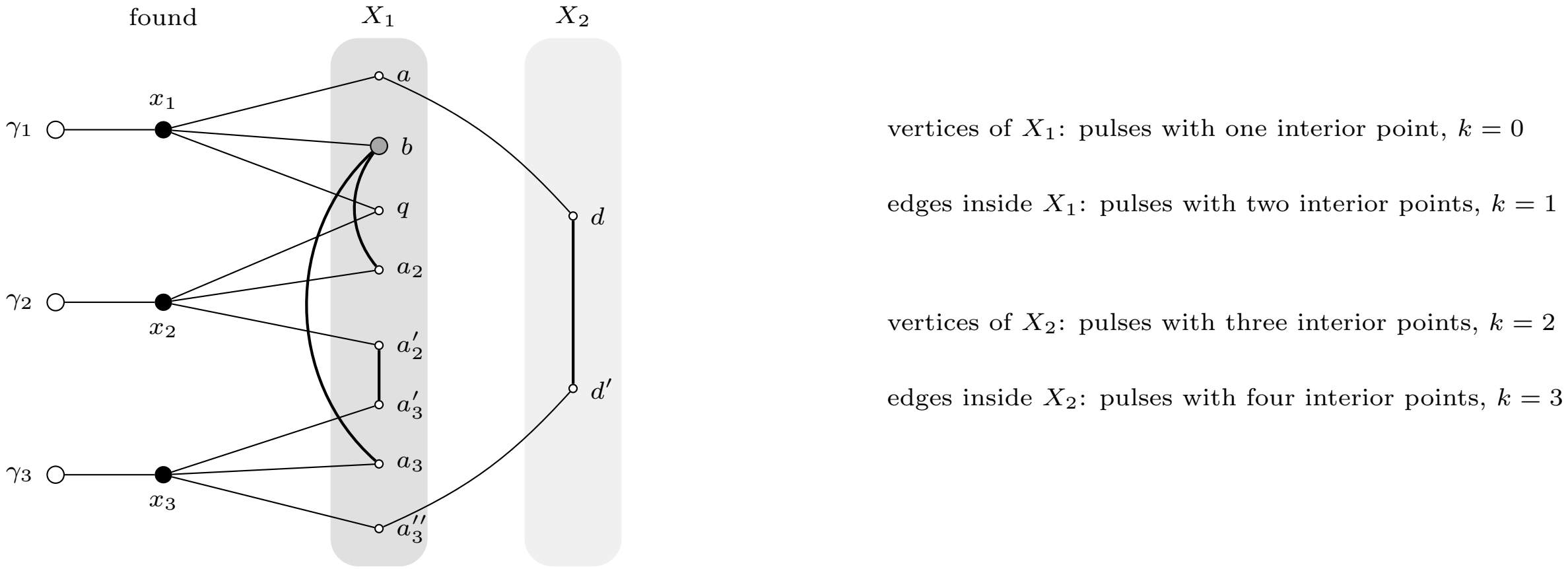
\begin{figure}[h]
\centering
\begin{tikzpicture}[scale=1.08]
  \draw[draw=none,fill=black!12,rounded corners=8pt] (1.55,-2.45) rectangle (2.45,2.45);
  \draw[draw=none,fill=black!6,rounded corners=8pt] (3.35,-2.45) rectangle (4.25,2.45);
  \node at (2,2.65) {$X_1$}; \node at (3.8,2.65) {$X_2$}; \node at (0,2.65) {found};
  \node[gv,label=left:$\gamma_1$] (g1) at (-1,1.6) {}; \node[gv,label=left:$\gamma_2$] (g2) at (-1,0) {}; \node[gv,label=left:$\gamma_3$] (g3) at (-1,-1.6) {};
  \node[xv,label=above:$x_1$] (x1) at (0,1.6) {}; \node[xv,label=below:$x_2$] (x2) at (0,0) {}; \node[xv,label=below:$x_3$] (x3) at (0,-1.6) {};
  \node[pv,label=right:$a$] (a) at (2,2.1) {}; \node[hv,label=right:$b$] (b) at (2,1.45) {}; \node[pv,label=right:$q$] (q) at (2,0.85) {};
  \node[pv,label=right:$a_2$] (a2) at (2,0.3) {}; \node[pv,label=right:$a_2'$] (a2p) at (2,-0.4) {};
  \node[pv,label=right:$a_3'$] (a3p) at (2,-0.95) {}; \node[pv,label=right:$a_3$] (a3) at (2,-1.5) {}; \node[pv,label=right:$a_3''$] (a3s) at (2,-2.1) {};
  \node[pv,label=right:$d$] (d) at (3.8,0.8) {}; \node[pv,label=right:$d'$] (dp) at (3.8,-0.8) {};
  \draw (g1)--(x1) (g2)--(x2) (g3)--(x3);
  \draw (x1)--(a) (x1)--(b) (x1)--(q) (x2)--(q) (x2)--(a2) (x2)--(a2p) (x3)--(a3p) (x3)--(a3) (x3)--(a3s);
  \draw[thick] (b) to[bend right=38] (a2); \draw[thick] (b) to[bend right=48] (a3); \draw[thick] (a2p) -- (a3p);
  \draw (a) to[bend left=12] (d); \draw (a3s) to[bend right=12] (dp); \draw[thick] (d)--(dp);
  \begin{scope}[xshift=6.6cm]
    \node[anchor=west,align=left] at (0,1.6) {vertices of $X_1$: pulses with one interior point, $k=0$};
    \node[anchor=west,align=left] at (0,0.9) {edges inside $X_1$: pulses with two interior points, $k=1$};
    \node[anchor=west,align=left] at (0,-0.2) {vertices of $X_2$: pulses with three interior points, $k=2$};
    \node[anchor=west,align=left] at (0,-0.9) {edges inside $X_2$: pulses with four interior points, $k=3$};
  \end{scope}
\end{tikzpicture}
\caption{The main example, Step 4. Thick: the edges inside the layers.}\label{Fig layers}
\end{figure}

\noindent In other words, a pulse which leaves $v$ and comes to $w$ through $2j-1$ or $2j$ interior points has no time to go
beyond the $j$-th layer. The pulses with $2j-1$ interior points touch the layer $X_j$ in at most one vertex; they give its vertices. Those with $2j$ interior points may pass one
edge inside $X_j$; they give these edges (Figure~\ref{Fig layers}).

\bul{Description.} Let the layers $X_1,\dots,X_{j-1}$ be chosen with all edges between their vertices. For
$j\geqslant2$ the number of open edges of $y\in X_{j-1}$ is $\nu_y$ minus the number of its edges already chosen;
for $j=1$ the previous layer is $Y_o$, and $y\in Y_o$ has $o_y$ open edges.
\begin{itemize}
\item[(a)] {\it The vertices of $X_j$.} Distribute the open edges of the previous layer among new vertices $x$ and choose the valences
$\nu_x\geqslant2$ of the latter, not less than the number of edges received, so that for all $v,w\in Y_o$
\begin{equation}\label{Eq new layer}
\sum_{x\in X_j}\frac{s_v(x)s_w(x)}{\nu_x}=\Phi_{vw}(2j-2)-\sum_{i<j}\sum_{x\in X_i}\nu_x\,\psi^{j-1}_v(x)\,\psi^{j-1}_w(x) .
\end{equation}
\item[(b)] {\it The edges inside $X_j$}, loops included. Choose them within the valences $\nu_x$ so that (\ref{Eq layer odd}) holds for all $v,w\in Y_o$.
\item[(c)] If there are open edges, pass to the layer $X_{j+1}$. If no choice in (a) or (b) is possible, return to the previous choice (backtracking). A choice is
also rejected if the sum of all valences chosen, increased by the number of open edges, exceeds $\nu(X)$ (every open edge adds at least $1$ to the valences of the new vertices).
\item[(d)] If there are no open edges, the unknown part is complete. It is accepted if the sum of its valences is $\nu(X)$ and if
the numbers $\Phi_{vw}(k)$ computed from it by Lemma~\ref{L unknown} are equal to the given ones for all $k\leqslant2(N-|Y|)$.
\end{itemize}

\bul{Meaning of the tests.} By Proposition~\ref{Prop layers} the conditions (a) and (b) for the first $j$ layers mean exactly that these layers give the right numbers
$\Phi_{vw}(k)$ for $k\leqslant2j-1$, i.e., for all pulses which have had time to return from them. A wrong choice can pass this test and be rejected only later, as happens with
the choice (A) in Section~\ref{ssec second example}. The test in (d) is sufficient: by Lemma~\ref{L sound} every graph which passes it has the given response.

\bul{Pruning of the search.} The right-hand side of (\ref{Eq new layer}) is known, and all terms on the left are nonnegative. Therefore most of the
choices are excluded while the layer is being composed. If the right-hand side vanishes for some $v,w$, no new vertex can be reached at this step both from $v$ and from
$w$. The valence of a new vertex is bounded from below by the quotients of $s_v(x)s_w(x)$ and the right-hand sides, and the valence of the last vertex is
determined. If two partial graphs differ only by a relabeling of the vertices of $X$, it suffices to consider one of them.

\bul{Main example.} The numbers $\Phi$ are

\begin{center}
\footnotesize
\renewcommand{\arraystretch}{1.3}
\begin{tabular}{|c|c|c|c|c|c|c|}
\hline
$k$ & $\Phi_{11}$ & $\Phi_{22}$ & $\Phi_{33}$ & $\Phi_{12}$ & $\Phi_{13}$ & $\Phi_{23}$\\
\hline
$0$ & $\frac43$ & $\frac32$ & $\frac32$ & $\frac12$ & $0$ & $0$\\
$1$ & $0$ & $0$ & $0$ & $\frac16$ & $\frac16$ & $\frac14$\\
$2$ & $\frac{17}{72}$ & $\frac5{24}$ & $\frac13$ & $0$ & $0$ & $\frac1{12}$\\
$3$ & $0$ & $0$ & $0$ & $\frac1{18}$ & $\frac{17}{144}$ & $\frac1{16}$\\
\hline
\end{tabular}
\end{center}

We describe the choices which lead to the graph.

{\it Layer 1, vertices} ($k=0$). Every $x_i$ has three open edges, and $\sum_{x\in
X_1}m_{x_ix}m_{x_kx}/\nu_x=\Phi_{ik}(0)$. For $i=1$, $k=2$ this is $\frac12$: $x_1$ and $x_2$ have a common neighbor $q$ of
valence $2$. For $i=k=1$ it is $\frac43=\frac12+\frac12+\frac13$: besides $q$, the vertex $x_1$ has a neighbor $a$
of valence $2$ and a neighbor $b$ of valence $3$. For $x_2$ and $x_3$ we have
$\frac32=\frac12+\frac12+\frac12$: the other neighbors $a_2,a_2'$ of $x_2$ and the neighbors $a_3,a_3',a_3''$ of $x_3$ have valence $2$.

{\it Layer 1, edges} ($k=1$). On $X_1$ we have $\psi_{x_i}(x)=m_{x_ix}/\nu_x$, so an edge between a neighbor $x$ of $x_i$ and a neighbor $y$ of $x_k$ contributes
$\frac1{\nu_x\nu_y}$ to $\Phi_{ik}(1)$. The equality $\Phi_{12}(1)=\frac16=\frac13\cdot\frac12$ means that $b$ is joined to a neighbor of
$x_2$, say $a_2$. Similarly, $\Phi_{13}(1)=\frac16$ means that $b$ is joined to a neighbor of $x_3$, say $a_3$, and $\Phi_{23}(1)=\frac14=\frac12\cdot\frac12$ means that
$a_2'$ is joined to $a_3'$. Now all three edges at $b$ are found, and the
hidden vertex is found together with the edges $x_1b$, $bx_2$, $bx_3$ of lengths $1,2,2$, and $x_1x_2$, $x_2x_3$ of lengths $2,3$. Two open edges remain, at $a$ and at $a_3''$.

{\it Layer 2, vertices} ($k=2$). By (\ref{Eq psi}) the values $\psi^1_{x_i}$ on $X_1$ are $\psi^1_{x_1}(a_2)=\psi^1_{x_1}(a_3)=\frac16$, $\psi^1_{x_2}(b)=\psi^1_{x_3}(b)=\frac16$,
$\psi^1_{x_2}(a_3')=\psi_{x_3}^1(a_2')=\frac14$, and zero in the other cases. Hence the right-hand sides of (\ref{Eq new layer}) are
$$
\Phi_{11}(2)-2\cdot2\cdot\tfrac1{36}=\tfrac18,\qquad \Phi_{33}(2)-3\cdot\tfrac1{36}-2\cdot\tfrac1{16}=\tfrac18,\qquad \Phi_{13}(2)-0=0,
$$
and zero for the other pairs. The new edges carry $s_{x_1}=\psi^0_{x_1}(a)=\frac12$ and $s_{x_3}=\psi_{x_3}^0(a_3'')=\frac12$. The value $0$ for the pair $(1,3)$ means
that $a$ and $a_3''$ have no common neighbor,
and $\frac18=\frac14\cdot\frac12$ that the new vertices $d$ and $d'$ have valence $2$.

{\it Layer 2, edges} ($k=3$). We have $\Phi_{13}(3)=\frac{17}{144}=2\cdot\frac1{36}+\frac1{16}$. The first two terms come from the edges $a_2b$ and $a_3b$, and
$\frac1{16}=\frac14\cdot\frac14$ means that $d$ is joined to $d'$. This
is the edge $x_1x_3$ of length $5$. No open edges remain, the sum of the valences is $33$, and all other pulses agree. The graph of Figure~\ref{Fig example} is found.

\noindent The choices described above are not the only ones which satisfy the equations for $k=0,1$. For example, two neighbors of $x_3$ of valence $2$ may be replaced by one
vertex of valence $4$ joined to $x_3$ by two edges, since $\frac12+\frac12=\frac44$. There are ten admissible choices of the first layer (up to a relabeling of the new
vertices), and for nine of them there is no second layer which satisfies the equations for $k=2,3$.
Therefore the graph of Figure~\ref{Fig example} is determined by its response in the class $\mathcal G_1$.

\subsection{A second example: three graphs with the same response}\label{ssec second example}

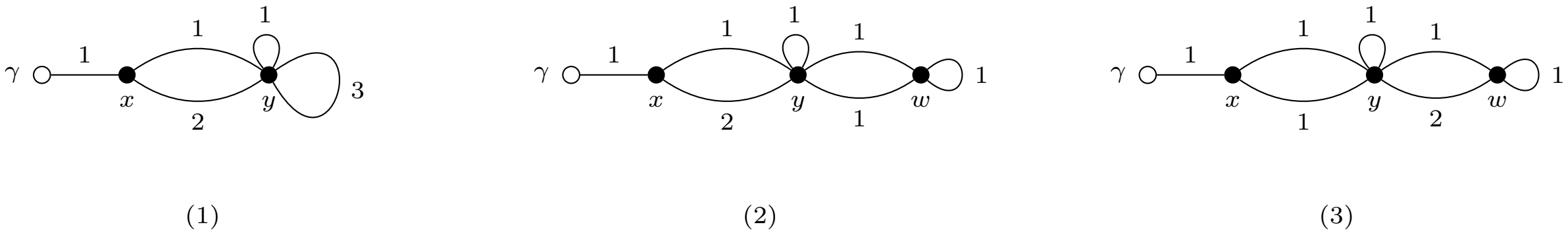
\begin{figure}[h]
\centering
\begin{tikzpicture}[scale=0.95]
  \begin{scope}
    \node[gv,label=left:$\gamma$] (g) at (0,0) {}; \node[xv,label=below:$x$] (x) at (0.9,0) {}; \node[xv,label=below:$y$] (y) at (2.4,0) {};
    \draw (g)--node[above]{$1$}(x); \draw (x) to[bend left=35] node[above]{$1$} (y); \draw (x) to[bend right=35] node[below]{$2$} (y);
    \draw (y) to[out=60,in=130,looseness=14] node[above]{$1$} (y); \draw (y) to[out=35,in=-60,looseness=26] node[right]{$3$} (y);
    \node at (1.7,-1.5) {(1)};
  \end{scope}
  \begin{scope}[xshift=5.6cm]
    \node[gv,label=left:$\gamma$] (g) at (0,0) {}; \node[xv,label=below:$x$] (x) at (0.9,0) {}; \node[xv,label=below:$y$] (y) at (2.4,0) {}; \node[xv,label=below:$w$] (w) at (3.7,0) {};
    \draw (g)--node[above]{$1$}(x); \draw (x) to[bend left=35] node[above]{$1$} (y); \draw (x) to[bend right=35] node[below]{$2$} (y);
    \draw (y) to[out=60,in=130,looseness=14] node[above]{$1$} (y); \draw (y) to[bend left=35] node[above]{$1$} (w); \draw (y) to[bend right=35] node[below]{$1$} (w);
    \draw (w) to[out=40,in=-40,looseness=14] node[right]{$1$} (w);
    \node at (2.0,-1.5) {(2)};
  \end{scope}
  \begin{scope}[xshift=11.7cm]
    \node[gv,label=left:$\gamma$] (g) at (0,0) {}; \node[xv,label=below:$x$] (x) at (0.9,0) {}; \node[xv,label=below:$y$] (y) at (2.4,0) {}; \node[xv,label=below:$w$] (w) at (3.7,0) {};
    \draw (g)--node[above]{$1$}(x); \draw (x) to[bend left=35] node[above]{$1$} (y); \draw (x) to[bend right=35] node[below]{$1$} (y);
    \draw (y) to[out=60,in=130,looseness=14] node[above]{$1$} (y); \draw (y) to[bend left=35] node[above]{$1$} (w); \draw (y) to[bend right=35] node[below]{$2$} (w);
    \draw (w) to[out=40,in=-40,looseness=14] node[right]{$1$} (w);
    \node at (2.0,-1.5) {(3)};
  \end{scope}
\end{tikzpicture}
\caption{All graphs in $\mathcal G_1$ with the response of the graph (1).}\label{Fig three}
\end{figure}

The following example is small enough to carry out the whole search by hand, and its solution is not unique. Let $\Omega$ be the graph (1) of Figure~\ref{Fig three} with
one boundary vertex and edges of lengths $1$ (to $\gamma$), $1$ and $2$ (from $x$ to $y$), $1$ and $3$ (loops at $y$). The input is the sequence
$$
M_1,M_2,\dots:\quad -\tfrac13,\ 0,\ -\tfrac{11}{27},\ \tfrac{32}{81},\ -\tfrac{35}{81},\ \tfrac{280}{729},\ \tfrac{485}{2187},\ \tfrac{1448}{2187},\ -\tfrac{833}{19683},\ \dots
$$

{\it Steps 1 and 2.} We have $\|c_\gamma\|^2=\frac12(1-\frac13)=\frac13$, so the vertex $x$ next to the boundary has
valence $3$ and two open edges; $N=4$ and $\|\mathbf 1\|^2=15$, so $|\Omega|=8$, and the
sum of the valences of the unknown part is $12$. There is only one source, and the data for the unknown part are
$$
\Phi(0),\Phi(1),\dots=\tfrac23,\ \tfrac29,\ \tfrac{17}{108},\ \tfrac{79}{648},\ \tfrac{205}{1944},\ \dots
$$
{\it Layer 1, vertices.} The two open edges lead to two vertices with $\frac1\nu+\frac1{\nu'}=\frac23$, i.e., with valences $3,3$ or $2,6$, or to one
vertex with $\frac4\nu=\frac23$, i.e., $\nu=6$.

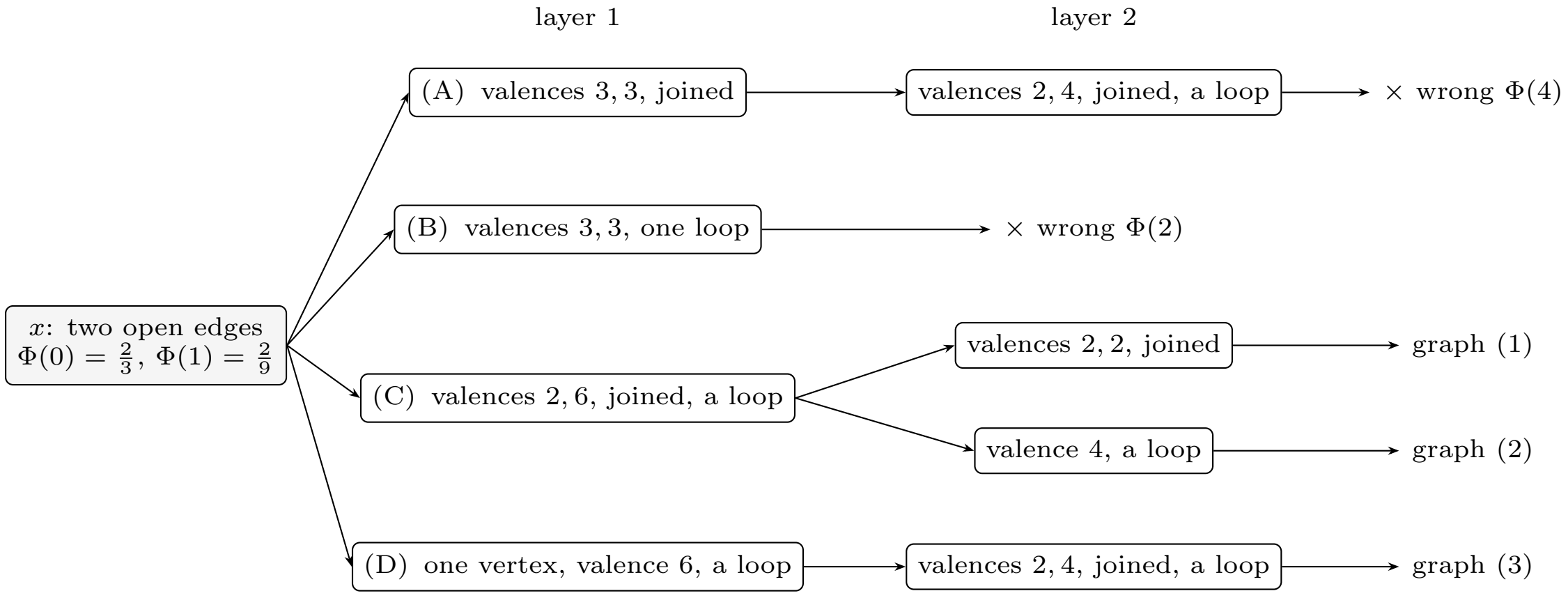
\begin{figure}[h]
\centering
\begin{tikzpicture}[scale=1,
  bx/.style={draw,rounded corners=2pt,align=center,font=\scriptsize,inner sep=3pt}]
  \node[bx,fill=black!4] (o) at (0,0) {$x$: two open edges\\ $\Phi(0)=\frac23$, $\Phi(1)=\frac29$};
  \node[bx] (A) at (4.1,2.4) {(A)\, valences $3,3$, joined}; \node[bx] (B) at (4.1,1.1) {(B)\, valences $3,3$, one loop};
  \node[bx] (C) at (4.1,-0.5) {(C)\, valences $2,6$, joined, a loop}; \node[bx] (D) at (4.1,-2.1) {(D)\, one vertex, valence $6$, a loop};
  \node[bx] (A1) at (9,2.4) {valences $2,4$, joined, a loop}; \node[bx] (C1) at (9,0.0) {valences $2,2$, joined}; \node[bx] (C2) at (9,-1.0) {valence $4$, a loop};
  \node[bx] (D1) at (9,-2.1) {valences $2,4$, joined, a loop};
  \node (rA) at (12.6,2.4) {$\times$\ wrong $\Phi(4)$}; \node (rB) at (9,1.1) {$\times$\ wrong $\Phi(2)$}; \node (r1) at (12.6,0.0) {graph (1)}; \node (r2) at (12.6,-1.0) {graph (2)}; \node (r3) at (12.6,-2.1) {graph (3)};
  \foreach \x in {A,B,C,D} \draw[-{Stealth[length=3pt]}] (o.east)--(\x.west);
  \draw[-{Stealth[length=3pt]}] (A)--(A1); \draw[-{Stealth[length=3pt]}] (B)--(rB); \draw[-{Stealth[length=3pt]}] (C.east)--(C1.west); \draw[-{Stealth[length=3pt]}] (C.east)--(C2.west); \draw[-{Stealth[length=3pt]}] (D)--(D1);
  \draw[-{Stealth[length=3pt]}] (A1)--(rA); \draw[-{Stealth[length=3pt]}] (C1)--(r1); \draw[-{Stealth[length=3pt]}] (C2)--(r2); \draw[-{Stealth[length=3pt]}] (D1)--(r3);
  \node at (4.1,3.1) {layer 1}; \node at (9,3.1) {layer 2};
\end{tikzpicture}
\caption{The complete search in the second example.}\label{Fig tree}
\end{figure}

{\it Layer 1, edges.} For the valences $3,3$ we have $\psi=\frac13$ at both vertices, and $\Phi(1)=\frac29$ means one edge between them or one loop at one of them. For $2,6$ we have $\psi=\frac12,\frac16$, and $\frac29=2\cdot\frac1{12}+2\cdot\frac1{36}$: one edge
between them and one loop at the vertex of valence $6$. For one vertex $\psi=\frac13$ and $\frac29=2\cdot\frac19$: one
loop. Thus there are four choices, (A), (B), (C), (D) in Figure~\ref{Fig tree}.

{\it Layer 2.} The right-hand sides of (\ref{Eq new layer}) in the four cases are $\frac1{12}$, $\frac1{108}$, $\frac1{36}$, $\frac1{12}$, and two open edges remain in each case. An open edge at a vertex with $\psi^0=\frac13$ carries $s=\frac13$, at the vertex of valence $6$ in (C) $s=\frac16$.
\begin{itemize}
\item[(A)] Two new vertices with $\frac19\big(\frac1\nu+\frac1{\nu'}\big)=\frac1{12}$, i.e., of valences $2,4$ (one vertex would have $\nu=\frac{16}3$). From $\Phi(3)$ we
obtain an edge between them and a loop at the vertex of valence $4$. The graph is complete, but
the next number is $\Phi(4)=\frac{829}{7776}$ instead of $\frac{205}{1944}=\frac{820}{7776}$. This choice is rejected in (d).
\item[(B)] Two new vertices would need $\frac1\nu+\frac1{\nu'}=\frac1{12}$, one new vertex $\nu=48$. In both cases the sum of the valences would be at least $48$, but it is $12$.
\item[(C)] $\frac1{36}\big(\frac1\nu+\frac1{\nu'}\big)=\frac1{36}$, i.e., two vertices of valence $2$, or $\frac19\cdot\frac1\nu=\frac1{36}$, one vertex of valence $4$. From $\Phi(3)$ we obtain an edge between the
two vertices, or a loop at the single one. This gives the graphs (1) and (2).
\item[(D)] As in (A), two vertices of valences $2,4$ with an edge between them and a loop at the second one. This is the graph (3).
\end{itemize}
In the cases (C) and (D) all pulses agree. Hence there are exactly three graphs in $\mathcal G_1$ with this response.

\section{Correctness and completeness}\label{sec correctness}

\subsection{Proof of Theorem~\ref{Th main}}\label{ssec proof main}

If $\Omega'\in\mathcal G_h$ has the boundary $\Gamma$ and the response of $\Omega$, then by Corollary~\ref{Cor data} its triple $(\spc H_\Gamma,A,\{c_\gamma\})$ is
identified with that of $\Omega$. The objects of $\Omega'$ are marked by a prime.

\begin{lemma}\label{L common}
The vertices found in Step 2 are common to all graphs with the given response: let $\Omega'$ be as above, and let $Y$ be the set found from the response. Then
for every $v\in Y$ the vector $\alpha_v$ is the vector of a vertex of $\Omega'$, and the numbers $\nu_v$, $m_{vw}$, $o_v$, $v,w\in Y$, for $\Omega'$ are the same.
\end{lemma}
\begin{proof}
For $v=v(\gamma)$ this is the case, since $c_\gamma=\alpha'_{v'(\gamma)}$. Suppose that the first claim is true for the
vertices found up to some moment. Then $\nu_v$, $m_{vw}$ for them are given by (\ref{Eq
walk}), and $z_v$, $o_v$ by (\ref{Eq open}), i.e., by the same formulas for both graphs. The vectors are orthogonal, so different vertices of $Y$ are different vertices
of $\Omega'$. If $o_v=1$, then $z_v$ is the vector of one vertex of $\Omega'$ as well.
\end{proof}

\begin{lemma}\label{L sound}
Let $\Omega'$ be a graph which consists of $\Gamma$, the vertices $Y$ with the edges found between them and to $\Gamma$, and of an arbitrary set $X'$ of vertices of valence $\geqslant2$ with
edges between them and $o_v$ edges to every $v\in Y$. If the numbers $\Phi'_{vw}(k)$, defined by the sums over the walks in Lemma~\ref{L unknown} for $\Omega'$, are equal to
$\Phi_{vw}(k)$ for $k\leqslant2(N-|Y|)$, then $\Omega'$ has the response of $\Omega$.
\end{lemma}
\begin{proof}
The number $\Phi_{vw}(i+j)$ is the inner product of $A_X^iz_v$ and $A_X^jz_w$ in the space $P_X\spc H_\Gamma$, whose dimension is $N-|Y|$. As in the proof of
Corollary~\ref{Cor data}, the dimension of the span of the vectors $A_X^iz_v$, $v\in Y_o$, $i\leqslant k$, stops growing at some $k=k_*<N-|Y|$, and the numbers
$\Phi_{vw}(k)$ with $k\leqslant2k_*+2\leqslant2(N-|Y|)$ determine this span with the vectors $z_v$ and the operator $A_X$ up to an orthogonal map. The same numbers belong
to $\Omega'$. Hence $\Phi'_{vw}(k)=\Phi_{vw}(k)$ for all $k$. The moment $\langle A^jc_\gamma,c_{\gamma'}\rangle$ is the sum over the walks
of $j$ edges in $V$ from $v(\gamma)$ to $v(\gamma')$ of the products of $\frac1{\nu}$ over all $j+1$ vertices of the
walk. Divide each walk into its parts in $Y$ and its excursions to the unknown part.
The sum over all excursions of a given duration from $v$ to $w$ is $\Phi_{vw}(k)$. Therefore the moments are expressed by the same formula in terms of the numbers
$\nu_v$, $m_{vw}$, $\Phi_{vw}(k)$, $v,w\in Y$. These numbers coincide for $\Omega$ and $\Omega'$, so the moments coincide, and by (\ref{Eq moments}) so do the pulses.
\end{proof}

\begin{proof}[Proof of Theorem~\ref{Th main}]\leavevmode\par
{\it Every graph found has the given response.} If the procedure stops in Step 2, then $\Omega'$ is the graph with the
vertices $Y$, $X'=\varnothing$ and all $\Phi_{vw}=0$, and Lemma~\ref{L sound} applies. For a graph found in Step 3 or 4 the condition of the lemma is checked at the end
of the step. The graph found is connected: by construction every vertex is
connected to $\Gamma$ by a path, and if two boundary vertices $\gamma,\gamma'$ were not connected to each other, all
pulses $M_j(\gamma',\gamma)$ would vanish, which is not the case for the connected graph
$\Omega$, since the first of them is positive. After the vertices of valence two are suppressed, we obtain a graph in $\mathcal G_h$. (It is not a single edge: for a single
edge Step 2 finds all vertices, and by Lemma~\ref{L common} the graph $\Omega$ would be a single edge as well.)

{\it All graphs are found.} Let $\Omega'\in\mathcal G_h$ have the response of $\Omega$. By Lemma~\ref{L common} it consists of the part $Y$, found in Step 2, and of the unknown part
$X'$ with the given numbers $o_v$. If there are no open edges, $\Omega'$ coincides with the graph found in Step 2. Otherwise apply Proposition~\ref{Prop layers} to $\Omega'$. Its
numbers $\Phi_{vw}(k)$ are those of $\Omega$, since they are computed in $\spc H_\Gamma$. Hence the layers of $\Omega'$ satisfy (\ref{Eq new layer}) and (\ref{Eq layer odd})
for all $j$. By Proposition~\ref{Prop length} the sum of its
valences is $\|\mathbf 1\|^2$, so the bound in (c) is not violated, and the conditions in (d) are satisfied. Therefore the sequence of the layers of
$\Omega'$ is one of the sequences of choices considered in Step 4. If a partial graph was omitted because it differs only
by a relabeling of the vertices from one considered before, the continuations of the
latter include a graph isometric to $\Omega'$.

{\it The procedure is finite.} In Step 2 every new vertex increases the dimension of the span of the found vectors, which is at most $N$. In Step 4 every layer contains at least one vertex, the sum of the valences is bounded, and
in every layer there are finitely many choices. The time interval is that of Corollary~\ref{Cor data}, since all quantities are computed from $(\spc H_\Gamma,A,\{c_\gamma\})$.
\end{proof}

\noindent {\it Efficiency.} It follows already from Proposition~\ref{Prop length} that the graphs with the given response can be found in finitely many steps: one
could examine all graphs with the given
total length. However, the number of these graphs grows faster than exponentially with the length, so such an exhaustive
search is not practicable. The advantage of the procedure is that every choice is tested
as soon as the pulses return from it. We have no theoretical bound for the number of partial graphs; in the computations of Section~\ref{sec computations} it is small.

\begin{corollary}\label{Cor trees}
If Step 2 ends without open edges, $\Omega$ is the only graph in $\mathcal G_h$ with its response. In particular, a
tree with commensurable edge lengths is determined by its response among all
graphs of the class $\mathcal G_h$, not only among trees.
\end{corollary}
\begin{proof}
The first claim follows from the proof above. For a tree, suppose that Step 2 ends with a nonempty set $X$ of vertices which are not found. Consider the subgraph of the edges having at
least one end in $X$. A vertex of $X$ has all its edges, at least two, in this subgraph, since the vertices $v(\gamma)$
are found; a vertex of $Y_o$ has at least two edges in it. Thus all its vertices have
valence $\geqslant2$, and it contains a cycle, which is impossible in a tree.
\end{proof}

\subsection{Unknown potential}\label{ssec potential}

Up to now the waves have been described by the equation $u_{tt}-u_{xx}=0$. Now let a real potential $q\in L_1(\Omega)$ be given on the edges, i.e., let
$u_{tt}-u_{xx}+qu=0$ with the same conditions at the vertices, and let $R_q$ be the response operator. The potential changes the waves, but not the amplitudes of the pulses.

\begin{propos}\label{Prop potential}
Let the control be the unit step $f_\gamma(t)=1$, $t>0$, at one boundary vertex $\gamma$ and zero at the others. Then for every $\gamma'\in\Gamma$ the function
$\frac12\big(f_{\gamma'}(t)+\int_0^t(R_qf)_{\gamma'}\,ds\big)$ is continuous for $t>0$ except at the times $(j+1)h$, where it has the jumps $M_j(\gamma',\gamma)$, the
same as for $q=0$. (Here $R_qf$ is a distribution, and the integral denotes its primitive vanishing for $t<0$.) Therefore
the procedure of Section~\ref{sec procedure}, applied to these jumps, gives a finite list of graphs containing $\Omega$, although $q$ is not known. If the list consists of one graph, $\Omega$ is determined by
$R_q$ in the class $\mathcal G_h$, whatever $q$ is.
\end{propos}
\begin{proof}
Let $u^0$ be the solution for $q=0$. Then $w:=u-u^0$ is the solution of $w_{tt}-w_{xx}=-qu$ with $w=0$ on $\Gamma$ and at $t=0$. For a source $F\in L_\infty((0,T);L_1(\Omega))$ the solution is
the sum of integrals of $F$ over finitely many characteristic triangles, reflected and divided at the vertices, so it is continuous, its maximum at time $t$ does not
exceed $C\int_0^t\|F(\cdot,s)\|_{L_1}ds$, and its derivative at $\gamma'$ is integrable in time. Since $u^0$ is bounded, the Volterra equation for $u$ is solved by
iterations in the space of bounded functions, and
$F=-qu$ belongs to the space above. Hence $\int_0^t\partial_ew(\gamma',s)\,ds$ is continuous. For $q=0$ the function in question is $k_{\gamma'}$, see (\ref{Eq in out}),
which by (\ref{Eq pulses}) has the jumps $M_j$. The second claim is Theorem~\ref{Th main}
for these numbers.
\end{proof}

\noindent Thus the graph is found before the potential. The recovery of $q$ on a known graph with cycles is another problem, which is not considered here; see
\cite[Ch.~21--23]{Kurasov_book} and, for one cycle, \cite{AvdEdw_2025,Kurasov_2009,Yurko_cycle}.

\subsection{Graphs without hidden vertices}\label{ssec accessible}

In this subsection vertices and edges are those of the original graph $\Omega$, not of the subdivided one. The {\it core} of $\Omega$ is its largest
subgraph in which all vertices have valence $\geqslant2$. We call an interior vertex of the core {\it hidden} if all its edges belong to the core.

\begin{theorem}\label{Th generated}
Let $\Omega\in\mathcal G_h$ have no hidden vertices, i.e., let a boundary edge or a tree be attached to every interior vertex of the core. Then Steps 1--3 give the graph $\Omega$ without any
search. In particular, two graphs in $\mathcal G_h$ without hidden vertices, with the same boundary and the same response, are isometric by an isometry fixing $\Gamma$.
\end{theorem}
\begin{proof}
1. {\it Step 2 finds all vertices of valence $\geqslant3$.} Call an edge of $\Omega$ passed if all points of $V$ on it are found. When Step 2 is no longer applicable, let
$\Omega_1$ be the union of the edges which are not passed. If an interior point
of an edge is found, it was reached from a neighboring point, and then Step 2 goes on up to the end of the edge; so the edges in $\Omega_1$ have no found interior points,
and the boundary edges are passed. A found vertex in $\Omega_1$ has at least two
edges in $\Omega_1$, otherwise Step 2 would be applicable. A vertex which is not found has all its edges in $\Omega_1$. Hence $\Omega_1$ lies in the core, and a vertex of
valence $\geqslant3$ which is not found would be hidden.

2. {\it Step 3 finds the remaining edges.} The unknown part now consists of chains between the found vertices. A chain of
length $\ell$ has $\ell-1$ interior points with $\nu=2$, and by Lemma~\ref{L unknown}
\begin{align*}
F_{vw}(k)&=\sum_\ell n_{vw}(\ell)\,(T_{\ell-1}^k)_{1,\ell-1}\quad(v\neq w),\\
F_{vv}(k)&=\sum_{w\neq v}\sum_\ell n_{vw}(\ell)(T_{\ell-1}^k)_{11}
+2\sum_\ell n_{vv}(\ell)\big[(T_{\ell-1}^k)_{11}+(T_{\ell-1}^k)_{1,\ell-1}\big],
\end{align*}
where $n_{vw}(\ell)$ is the number of chains of length $\ell$. Since $(T_{\ell-1}^k)_{1,\ell-1}$ is $0$ for
$k<\ell-2$ and $1$ for $k=\ell-2$, the first nonzero value of $F_{vw}$ gives the
shortest chains, and after the subtraction of their contribution the next ones are found. Let $F'_{vv}$ be the remainder of $F_{vv}$ after the subtraction of the first
sum, and let $L$ be the number of loops, i.e., half of the number of remaining open edges at
$v$. For $k<2(\ell-1)$ the number $(T_{\ell-1}^k)_{11}$ is equal to the number $C_k$ of closed walks of $k$ steps on the half-line and does not depend on $\ell$.
Therefore the first $k$ with $F_{vv}'(k)\neq2LC_k$ is $\ell-2$ for the shortest
loops, and the difference is $2n_{vv}(\ell)$. Subtract their contribution and repeat.

3. All these operations are determined by the response. For two graphs without hidden vertices and with the same
response the operations are the same, and the result is isometric to both.
\end{proof}

\noindent Theorem~\ref{Th generated} compares only graphs without hidden vertices. There may be further graphs in $\mathcal G_h$ with the same response which have hidden
vertices, as in the left part of Figure~\ref{Fig gluing}. They are found in Step 4. Thus uniqueness in $\mathcal G_h$ is decided by Step 4 in this case as well.

\begin{remark}\label{Rem peeling}
For zero potential the uniqueness in Theorem~\ref{Th generated} can also be obtained by known methods, even for arbitrary lengths. After leaf peeling
\cite{AvdKur_2008,AvdMikhNur_2017}, \cite[Sect.~20.5 and 21.1]{Kurasov_book} one has the Titchmarsh--Weyl matrix of the core with all its vertices as contact points,
and for $s>0$
$$
\mathbf M_{vw}(-s^2)=\sum_{e}\frac s{\sinh s\ell_e}\quad(v\neq w),\qquad
\mathbf M_{vv}(-s^2)=-\sum_{e'}s\coth s\ell_{e'}-\sum_{e''}2s\tanh\frac{s\ell_{e''}}2 ,
$$
where $e$ runs over the edges between $v$ and $w$, $e'$ over the edges from $v$ to other vertices, $e''$ over the loops at $v$. The behavior as $s\to\infty$ gives the
edges one after another, beginning with the shortest ones. (If there are no loops and parallel edges and the Dirichlet spectra of the edges are pairwise disjoint,
this matrix determines the graph even together with an unknown potential \cite[Theorem~21.8]{Kurasov_book}.) Step 3 is the discrete
form of this argument. The main point of the paper is therefore not Theorem~\ref{Th generated} but the fact that hidden vertices are admitted.
\end{remark}

\section{The set of all solutions}\label{sec solutions}

Different graphs can have the same response. In this section all solutions are described as systems of vectors in the same space $\spc H_\Gamma$, and two
ways to pass from one solution to another are given.

\subsection{Graphs as systems of vectors}\label{ssec criterion}

For a graph with the given response the vector $\alpha_v$ of a vertex need not lie in $\spc H_\Gamma$; only its projection $a_v=P\alpha_v$ is seen from the boundary
(Section~\ref{ssec vertex space}).

\begin{theorem}\label{Th criterion}
Let $(\spc H_\Gamma,A,\{c_\gamma\})$ be given by the response of $\Omega\in\mathcal G_h$.

{\rm(i)} For every graph in $\mathcal G_h$ with this response the vectors $a_v=P\alpha_v$ of its vertices are nonzero and satisfy
\begin{itemize}
\item[(V1)] $c_\gamma=a_{v(\gamma)}$ and $\|c_\gamma\|^2=1/\nu_{v(\gamma)}$ for all $\gamma\in\Gamma$;
\item[(V2)] $\nu_vAa_v=\sum_{w}m_{vw}a_w$ for all $v$;
\item[(V3)] $\sum_v\nu_v\langle y,a_v\rangle^2=\|y\|^2$ for all $y\in \spc H_\Gamma$.
\end{itemize}

{\rm(ii)} Conversely, let a finite set $V'$, a map $v:\Gamma\to V'$, a symmetric matrix of integers $m_{vw}\geqslant0$ with even $m_{vv}$ and nonzero vectors $a_v\in \spc H_\Gamma$,
$v,w\in V'$, be given such that the numbers $\nu_v$ defined by {\rm(\ref{Eq valence})} are $\geqslant2$ and {\rm(V1)}--{\rm(V3)} hold. Then the graph with these vertices and
edges is connected and has the response of $\Omega$.
\end{theorem}
\begin{proof}
(i) Since $P$ commutes with $A$ and $Pc_\gamma=c_\gamma$, the relations (V1) and (V2) follow from (\ref{Eq walk}). For $y\in \spc H_\Gamma$ the sum in (V3) is $\sum_v\nu_vy(v)^2=\|y\|^2$. By
Proposition~\ref{Prop length}, $\langle\mathbf 1,a_v\rangle=1$, so $a_v\neq0$.

(ii) Let $\ell_2(V')$, $A'$, $\alpha'_v$, $c'_\gamma$ be the objects of Section~\ref{ssec vertex space} for the graph defined by the given numbers. Consider the map which takes
$y\in \spc H_\Gamma$ to the function $(\iota y)(v):=\langle y,a_v\rangle$ on $V'$. By (V3) it is an isometry of $\spc H_\Gamma$ into $\ell_2(V')$. By (V2), $(\iota Ay)(v)=\langle y,Aa_v\rangle=\nu_v^{-1}\sum_wm_{vw}(\iota y)(w)=(A'\iota y)(v)$. By (V1) and
(V3) for $y=c_\gamma=a_{v(\gamma)}$,
$$
\|c_\gamma\|^2=\sum_w\nu_w\langle c_\gamma,a_w\rangle^2\geqslant\nu_{v(\gamma)}\|c_\gamma\|^4=\|c_\gamma\|^2 ,
$$
so $\langle c_\gamma,a_w\rangle=0$ for $w\neq v(\gamma)$, i.e., $\iota c_\gamma=c'_\gamma$. Therefore the moments $\langle A^jc_\gamma,c_{\gamma'}\rangle$ of both graphs are the same, and by (\ref{Eq moments}) so are the pulses. If the graph had
a component without boundary vertices, then $\iota \spc H_\Gamma$, spanned by $A'^jc'_\gamma$, would consist of functions equal to zero on it, i.e., $a_v=0$ for its vertices. If it
had two components with boundary vertices $\gamma$ and $\gamma'$, all
pulses between them would vanish, which is not the case for $\Omega$.
\end{proof}

\noindent Thus solving the inverse problem amounts to finding all systems of vectors with (V1)--(V3) in the given space with the given operator. The procedure of
Section~\ref{sec procedure} does this without computing the vectors of the vertices which are not found in Step 2. If $\spc H_\Gamma=\ell_2(V)$, we call the graph {\it
visible}; in the language of control theory this means that the pair $(A,\{c_\gamma\})$ is controllable. Then $a_v=\alpha_v$, and the vectors of the vertices form an
orthogonal basis of $\spc H_\Gamma$. In general $N\leqslant|V|$, and the inequality can be strict. For
example, a graph is not visible if it contains a cycle the lengths of whose edges are all divisible by some $n\geqslant3$: the function equal to $\sin(2\pi s/n)$ along the cycle and to
zero elsewhere vanishes at the branching vertices, is an eigenfunction of $A$, hence orthogonal to all $A^jc_\gamma$, and is not produced from the
boundary. The procedure does not require visibility.

\subsection{Gluing}\label{ssec gluing}

\begin{propos}\label{Prop gluing}
Let $v\neq w$ be two vertices of a graph in $\mathcal G_h$ such that every wave sent from the boundary takes equal values at $v$ and $w$ at every moment. If $v$ and $w$
are glued into one vertex and all edges are kept, the response does not change.
\end{propos}
\begin{proof}
The assumption means that $a_v=a_w$. By the proof of Theorem~\ref{Th criterion} the vectors $a_{v(\gamma)}=c_\gamma$ are orthogonal to all the others, so $v$ and $w$ are not adjacent to $\Gamma$. For the glued vertex $\nu=\nu_v+\nu_w$, and its equation
(V2) is the sum of those for $v$ and $w$. The other conditions do not change, and Theorem~\ref{Th criterion} applies.
\end{proof}

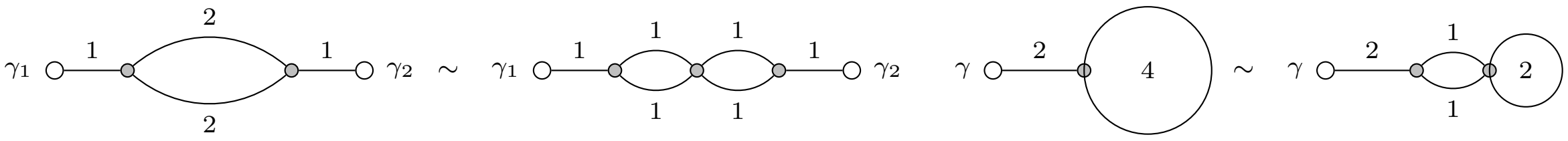
\begin{figure}[h]
\centering
\begin{tikzpicture}[scale=0.9,
  iv/.style={circle,draw=black,fill=black!25,inner sep=1.3pt}]
  \begin{scope}
    \node[gv,label=left:$\gamma_1$] (g1) at (0,0) {}; \node[iv] (u) at (0.8,0) {}; \node[iv] (w) at (2.6,0) {}; \node[gv,label=right:$\gamma_2$] (g2) at (3.4,0) {};
    \draw (g1)--node[above]{$1$}(u) (w)--node[above]{$1$}(g2);
    \draw (u) to[bend left=40] node[above]{$2$} (w); \draw (u) to[bend right=40] node[below]{$2$} (w);
  \end{scope}
  \node at (4.32,0) {$\sim$};
  \begin{scope}[xshift=5.35cm]
    \node[gv,label=left:$\gamma_1$] (g1) at (0,0) {}; \node[iv] (u) at (0.8,0) {}; \node[iv] (m) at (1.7,0) {}; \node[iv] (w) at (2.6,0) {}; \node[gv,label=right:$\gamma_2$] (g2) at (3.4,0) {};
    \draw (g1)--node[above]{$1$}(u) (w)--node[above]{$1$}(g2);
    \draw (u) to[bend left=45] node[above]{$1$} (m) (u) to[bend right=45] node[below]{$1$} (m);
    \draw (m) to[bend left=45] node[above]{$1$} (w) (m) to[bend right=45] node[below]{$1$} (w);
  \end{scope}
  \begin{scope}[xshift=10.3cm]
    \node[gv,label=left:$\gamma$] (g) at (0,0) {}; \node[iv] (z) at (1.0,0) {};
    \draw (g)--node[above]{$2$}(z); \draw (1.7,0) circle (0.7); \node at (1.7,0) {$4$};
  \end{scope}
  \node at (13.05,0) {$\sim$};
  \begin{scope}[xshift=13.95cm]
    \node[gv,label=left:$\gamma$] (g) at (0,0) {}; \node[iv] (z) at (1.0,0) {}; \node[iv] (m) at (1.8,0) {};
    \draw (g)--node[above]{$2$}(z); \draw (z) to[bend left=45] node[above]{$1$} (m) (z) to[bend right=45] node[below]{$1$} (m);
    \draw (2.2,0) circle (0.4); \node at (2.2,0) {$2$};
  \end{scope}
\end{tikzpicture}
\caption{Two examples of gluing. Left: the midpoints of two parallel edges. Right: the two points of a loop at the distance $1$ from its vertex.}\label{Fig gluing}
\end{figure}

\noindent For example, the points of two parallel edges of equal length at the same distance from their common end can be glued, and a loop can be folded in this way
(Figure~\ref{Fig gluing}). If $v$ and $w$ are exchanged by a symmetry of the graph which fixes $\Gamma$, as in these examples, the proposition is known
\cite{BomanKurasov_2005,KurasovMuller_2024}; the left pair in Figure~\ref{Fig gluing} is contained in \cite[Theorem~13]{KurasovStenberg_2002}, with half-lines
instead of the boundary edges.

\noindent In the example of Section~\ref{ssec second example} the graph (2) is obtained from (1) by gluing the two interior points of the loop of length $3$. If all
vertices with equal vectors $a_v$ are glued, we obtain
the {\it reduced graph}.

\subsection{Switching}\label{ssec switching}

There are also graphs with the same response which are not related by gluing, for example the graphs (1) and (3) in
Figure~\ref{Fig three}. Such pairs are known: in \cite[Fig.~1]{KurasovEtAl_2025} two graphs arise from one and the same graph when a half-line is attached at one or
at the other of two vertices; the Titchmarsh--Weyl functions at these vertices are equal, although no symmetry exchanges them. In general, a part of a graph can be
replaced by another one with the same Titchmarsh--Weyl matrix \cite[Theorem~1]{KurasovEtAl_2025}, \cite[Sect.~6]{KurasovMuller_2024}. The following proposition
explains our example and shows
that it can be placed inside any graph.

\begin{propos}\label{Prop switching}
Let $x$ be a vertex of a graph in $\mathcal G_h$, to which the part of the graph {\rm(1)} in Figure~\ref{Fig three} lying to the right of $x$ is attached: the edges of lengths $1$ and $2$ from $x$ to $y$ and the loops of lengths $1$ and $3$ at $y$. The rest of the graph is
arbitrary. If this part is replaced by the corresponding part of the graph {\rm(3)}, the response does not change. If the other edges at $x$ are boundary edges, the reduced graphs of the two graphs are different.
\end{propos}
\begin{proof}
Let $q$ be the midpoint of the edge of length $2$ in (1), and let $r$ be the vertex obtained by gluing the two interior points of the loop of length $3$, which is allowed
by Proposition~\ref{Prop gluing}. We denote the vectors $a_v$ by the letters of the vertices. The
valences are $\nu_y=6$, $\nu_q=2$, $\nu_r=4$, and (V2) reads
$$
6Ay=x+q+2y+2r,\qquad 2Aq=x+y,\qquad 4Ar=2y+2r .
$$
Put $\tilde y:=\frac12(y+q)$, $\tilde s:=\frac12(3y-q)$. Since $y+q=2\tilde y$, the equation at $x$ holds with two edges from $x$ to $\tilde y$ instead of the edges to $y$ and $q$. Further,
\begin{align*}
6A\tilde y&=3Ay+3Aq=2x+\tfrac52y+\tfrac12q+r=2x+2\tilde y+\tilde s+r,\\
2A\tilde s&=3Ay-Aq=\tfrac12y+\tfrac12q+r=\tilde y+r,\\
4Ar&=2y+2r=\tilde y+\tilde s+2r .
\end{align*}
These are the equations (V2) for the graph (3), where $\tilde y$ stands for $y$, $r$ for $w$, and $\tilde s$ is the midpoint
of the edge of length $2$; the valences are $6,4,2$. Finally, for all $z\in \spc H_\Gamma$
$$
6\,\langle z,\tilde y\rangle^2+2\,\langle z,\tilde s\rangle^2
=\tfrac32\,\langle z,y+q\rangle^2+\tfrac12\,\langle z,3y-q\rangle^2
=6\,\langle z,y\rangle^2+2\,\langle z,q\rangle^2 ,
$$
so (V3) is preserved. The vectors are nonzero, since $\langle\mathbf 1,\tilde y\rangle=\langle\mathbf 1,\tilde s\rangle=1$. By Theorem~\ref{Th criterion} the response is the same. If the other edges at $x$ are boundary edges, $x$ is found in Step 2, so its vector lies in $\spc H_\Gamma$ and is orthogonal to the others. Then $y\neq q$: otherwise the equations for $y$ and
$q$ give $r=x$. Hence in the reduced graph of the first graph $x$ is joined to $y$ and $q$, and in that of the second one, apart from the boundary edges, only to $\tilde y$.
\end{proof}

\noindent Thus non-uniqueness is not only a matter of symmetries. The same is true for the equality of waves in Proposition~\ref{Prop gluing}: if the parts of the
graphs (1) and (3) lying to the right of $x$ are attached to one and the same vertex, the interior points of the loop of length $3$ in the first part carry the same
waves as the vertex $w$ of the second one. (For two copies of the first part the vectors $r$ are equal by symmetry, and the switching of one copy does not change its
vector $r$.) Loops and parallel edges are not essential for the non-uniqueness, either. By gluing one can pass from one simple graph to another; it is enough that the
edges at the two glued vertices lead to different vertices. For example, take a wheel with four spokes and with a boundary
edge at its center, and let two opposite edges of the rim have length $2$ and all other edges length $1$. The rotation by $180^\circ$ preserves the graph and the
boundary, so the midpoints of the two long edges can be glued. The following proposition gives simple graphs with the same response which are not related by gluing.

\begin{propos}\label{Prop simple}
Let a graph in $\mathcal G_h$ contain six vertices $x_{ij}=x_{ji}$, $1\leqslant i<j\leqslant4$, and four vertices $y_1,\dots,y_4$ of valence three, such that every $y_i$ is joined by
edges of length $1$ to the three vertices $x_{ij}$, $j\neq i$. The rest of the graph is arbitrary. If every $y_i$ is joined instead to the three vertices $x_{jk}$,
$j,k\neq i$, the response does not change.
\end{propos}
\begin{proof}
We denote the vectors $a_v$ by the letters of the vertices and put $\sigma:=\frac12(y_1+y_2+y_3+y_4)$, $\tilde y_i:=\sigma-y_i$. For $\{i,j,k,l\}=\{1,2,3,4\}$ we have $\tilde y_k+\tilde
y_l=2\sigma-y_k-y_l=y_i+y_j$, so the equations (V2) at the vertices $x_{ij}$ hold with the new edges. By (V2) at $y_i$, $3Ay_i=\sum_{j\neq i}x_{ij}$. In the sum of these four equations every
$x_{jk}$ occurs twice, so $3A\sigma=\sum_{j<k}x_{jk}$, and $3A\tilde y_i=3A\sigma-3Ay_i$ is the sum of the three vectors $x_{jk}$ with $j,k\neq i$. These are the
equations (V2) at the new vertices. For $z\in \spc H_\Gamma$
$$
\sum_i\langle z,\tilde y_i\rangle^2=4\langle z,\sigma\rangle^2-2\langle z,\sigma\rangle\langle z,2\sigma\rangle+\sum_i\langle z,y_i\rangle^2=\sum_i\langle z,y_i\rangle^2 ,
$$
so (V3) is preserved, and $\langle\mathbf 1,\tilde y_i\rangle=2-1=1$, so the vectors are nonzero. By Theorem~\ref{Th criterion} the response is the same.
\end{proof}

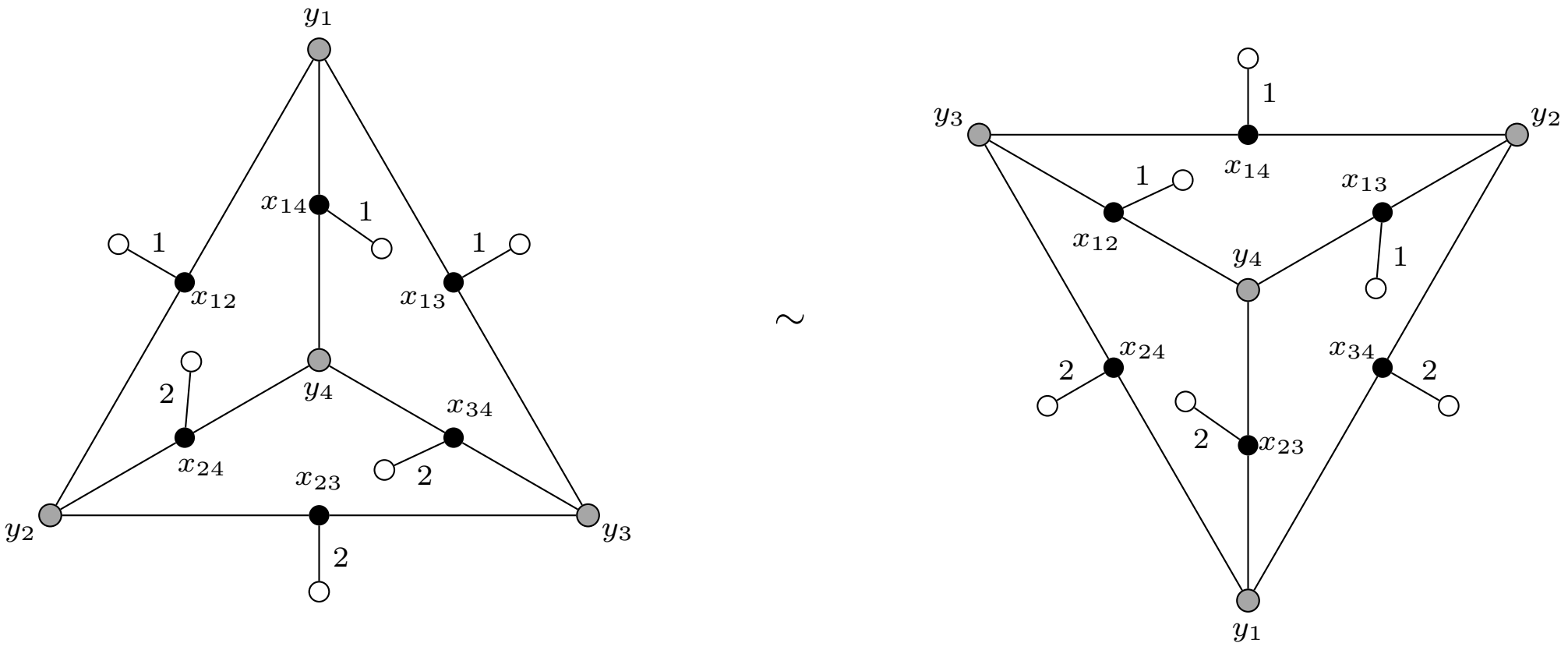
\begin{figure}[h]
\centering
\begin{tikzpicture}[scale=1.08,
  gv/.style={circle,draw,fill=white,inner sep=1.7pt}, xv/.style={circle,draw,fill,inner sep=1.6pt}, hv/.style={circle,draw,fill=black!35,inner sep=1.9pt}]
  \begin{scope}
    \foreach \n/\a in {14/90,12/150,24/210,23/270,34/330,13/30} \node[xv] (x\n) at (\a:1.22) {};
    \foreach \n/\a/\d in {1/90/2.44,2/210/2.44,3/330/2.44,4/0/0} \node[hv] (y\n) at (\a:\d) {};
    \foreach \y/\p/\q/\r in {1/12/13/14,2/12/23/24,3/13/23/34,4/14/24/34} \draw (y\y)--(x\p) (y\y)--(x\q) (y\y)--(x\r);
    \foreach \n/\d/\l/\e/\c in {12/150/1/60/330,13/30/1/120/210,23/270/2/0/90,14/325/1/55/180,24/85/2/175/300,34/205/2/295/60} {
      \path (x\n) ++(\d:0.6) node[gv] (g\n) {}; \draw (g\n)--(x\n); \path (x\n) ++(\d:0.33) ++(\e:0.17) node {$\l$};
      \path (x\n) ++(\c:0.27) node {$x_{\n}$}; }
    \path (y1) ++(90:0.25) node {$y_1$} (y2) ++(210:0.27) node {$y_2$} (y3) ++(330:0.27) node {$y_3$} (y4) ++(270:0.25) node {$y_4$};
  \end{scope}
  \node at (3.7,0.3) {\normalsize $\sim$};
  \begin{scope}[xshift=7.3cm,yshift=0.55cm]
    \foreach \n/\a in {14/90,12/150,24/210,23/270,34/330,13/30} \node[xv] (x\n) at (\a:1.22) {};
    \foreach \n/\a/\d in {1/270/2.44,2/30/2.44,3/150/2.44,4/0/0} \node[hv] (y\n) at (\a:\d) {};
    \foreach \y/\p/\q/\r in {1/23/24/34,2/13/14/34,3/12/14/24,4/12/13/23} \draw (y\y)--(x\p) (y\y)--(x\q) (y\y)--(x\r);
    \foreach \n/\d/\l/\e/\c in {14/90/1/0/270,24/210/2/120/30,34/330/2/60/150,12/25/1/115/240,13/265/1/355/120,23/145/2/235/0} {
      \path (x\n) ++(\d:0.6) node[gv] (g\n) {}; \draw (g\n)--(x\n); \path (x\n) ++(\d:0.33) ++(\e:0.17) node {$\l$};
      \path (x\n) ++(\c:0.27) node {$x_{\n}$}; }
    \path (y1) ++(270:0.25) node {$y_1$} (y2) ++(30:0.27) node {$y_2$} (y3) ++(150:0.27) node {$y_3$} (y4) ++(90:0.25) node {$y_4$};
  \end{scope}
\end{tikzpicture}
\caption{Two simple graphs with the same response. The vertices $x_{ij}$ (dark) are at the same places in both pictures and carry the same
boundary edges, whose lengths are given; all other edges
have length $1$.}\label{Fig simple}
\end{figure}

\noindent In the simplest case every $x_{ij}$ carries one boundary edge and has no other edges except those to the
$y_i$ (Figure~\ref{Fig simple}). Then both graphs are simple. If the boundary edges at
$x_{12}$, $x_{13}$, $x_{14}$ have length $1$ and the other three length $2$, the graphs are not isometric, even
if the labels of the boundary vertices are disregarded: in the first graph
$x_{12}$, $x_{13}$, $x_{14}$ have a common neighbor, in the second one they have none. They are not related by gluing, since both are visible, and the complete search
gives no other graphs in $\mathcal G_1$ with this
response. In algebraic graph theory the replacement of $y_i$ by $\tilde y_i$ is known as {\it Godsil--McKay switching} \cite{GodsilMcKay_1982}; it produces cospectral
graphs, and here it preserves the whole response.

The reason why the response does not change can also be seen from the walks. A walk passes $y_i$ on its way from one neighbor of $y_i$ to another, so all that matters is
how many common neighbors among the $y_i$ every two of the vertices $x_{ij}$ have, and these numbers are the same in both graphs. This argument gives a
more general statement.

\begin{propos}\label{Prop blocks}
Let $Z$ be a set of interior vertices of a graph in $\mathcal G_h$ such that every $z\in Z$ is joined by $k$ edges to $k$ different interior vertices outside of $Z$,
which form the {\it block} of $z$, and has no other edges. Let the number $k$ and the length of these edges be the same for all $z\in Z$. If the blocks are replaced
by other blocks of $k$ vertices such that every two vertices lie together in the same number of blocks as before, the response does not change.
\end{propos}
\begin{proof}
The response is determined by the moments, and these are sums over walks (see the proof of Lemma~\ref{L sound}). Divide every walk into its parts outside of the
stars formed by the vertices $z\in Z$ with their edges and its excursions into the stars. An excursion leads from a vertex $x$ of a block to a vertex $x'$ of the
same block. The stars are equal and symmetric, so the sum over the excursions of a given duration from $x$ to $x'$ is the same for all blocks containing $x$ and
$x'$ and depends only on whether $x=x'$. Hence it remains to count the blocks. The number of blocks containing $x$ and $x'\neq x$ does not change by the assumption.
The number of blocks containing $x$, multiplied by $k-1$, is the sum of these numbers over all $x'\neq x$. Therefore neither this number nor the valence of $x$ changes.
The new graph is connected, since two vertices which had a common block have one again.
\end{proof}

\noindent The proposition can also be derived from the Titchmarsh--Weyl matrix of a bipartite graph with equal edges \cite[Example~2]{KurasovMuller_2024}: it depends
on the blocks only through the numbers of blocks which contain two given vertices. Proposition~\ref{Prop simple} is the smallest example with $k=3$. In the theory of
combinatorial designs such replacements are called {\it trades}; here a
{\it Pasch configuration} of four triples is replaced by the opposite one \cite{ColbournRosa_1999}. Proposition~\ref{Prop blocks} shows how many graphs can have the same
response. Let a boundary edge be attached to each of $n$ vertices, let the blocks form a {\it Steiner triple system} on these vertices, i.e., let $k=3$ and let every
two of the $n$ vertices lie together in exactly one block, and let all lengths be $1$. These graphs are simple, their total length is
$n(n+1)/2$, and their response depends only on $n$ and not on the system. The number of Steiner triple systems on $n$ given points is
$(n/{\rm e}^2+o(n))^{n^2/6}$, if $n\equiv1$ or $3\pmod6$ \cite{Keevash_2018}. Hence the number of graphs with the same response can grow faster than exponentially with
the total length, even in the class of simple graphs. For $n=7$ there are $30$ such systems, the {\it Fano planes} on the seven given points, and the
complete search gives exactly these $30$ graphs.

\section{Computations}\label{sec computations}

The procedure was implemented in exact rational arithmetic. The project {\it Commensurable Graph Reconstruction}
\cite{commensurable_reconstruction}, which is supplementary to this paper, contains a program which shows the steps of
Section~\ref{sec procedure} for any graph with commensurable lengths, and the scripts for all computations of the paper: the numbers of the two
examples of Section~\ref{sec procedure} with the complete searches, numerical checks of the statements on the eikonals, on
gluing and switching, and on the potential, and the results of this section. The program and the scripts were written with the help of an AI tool, see the statement
before the list of references; the tests of their results are described below. The input consists only of the list of the pulses $M_j$. For every graph the pulses were computed from
the walks, and the pulses of the graphs found were compared with the given ones; they always coincided, in accordance with Theorem~\ref{Th main}. The times given below do
not include these two computations; they were measured on one core of a $2.1$~GHz processor. Here vertices are those of the graphs before the subdivision.

\bul{All small graphs.} We considered all graphs with $|\Gamma|$ boundary vertices, at most $p$ interior vertices, edges of
lengths $1,2,3$, at most two edges between any two vertices and at most two loops at every vertex, and total length at most $9$. The vertices are labeled, so isometric
graphs with different labelings are counted separately. For all of them the procedure was run until the first graph was found; then for every response which occurs, Step
4 was carried out to its end, which gives all graphs in $\mathcal G_1$ with this response (Table~\ref{Tab small}).

\begin{table}[h]
\centering
\footnotesize
\renewcommand{\arraystretch}{1.15}
\begin{tabular}{|c|c|r|r|r|r|r|r|r|}
\hline
$|\Gamma|$ & $p$ & graphs & \begin{tabular}{@{}c@{}}by Steps 1--3\\ only\end{tabular} &
\begin{tabular}{@{}c@{}}not visible\\ after gluing\end{tabular} &
responses & \begin{tabular}{@{}c@{}}with one\\ graph\end{tabular} &
\begin{tabular}{@{}c@{}}with one\\ reduced graph\end{tabular} &
\begin{tabular}{@{}c@{}}most graphs\\ per response\end{tabular}\\
\hline
1 & 2 & 1005 & 391 & 66 & 482 & 209 & 468 & 19\\
2 & 2 & 2422 & 1966 & 42 & 1204 & 792 & 1199 & 8\\
3 & 2 & 4388 & 4182 & 12 & 2235 & 1845 & 2234 & 7\\
2 & 3 & 22990 & 14362 & 312 & 4305 & 3370 & 4291 & 8\\
3 & 3 & 32558 & 28902 & 60 & 6632 & 5937 & 6628 & 7\\
\hline
\end{tabular}
\caption{All graphs with $|\Gamma|$ boundary vertices, at most $p$ interior vertices and total length at most $9$.}\label{Tab small}
\end{table}

\noindent A graph with the given response was found in all cases, visible or not. (``Not visible after gluing'' means that the reduced graph is not visible.) As a
test of completeness, all enumerated graphs with the same response were compared with the graphs found from this
response: each of them was isometric to one of the latter. No search took more than $0.1$~s. For
most responses the graph is unique or unique after gluing; in the other cases there are, as in
Proposition~\ref{Prop switching}, graphs not related by gluing. For all graphs without hidden vertices in the five ranges ($27$, $1526$, $3854$, $1526$ and
$16070$ graphs in the rows of Table~\ref{Tab small}) only Steps 1--3 were used, and the graph found was isometric to $\Omega$, as stated in Theorem~\ref{Th generated}.

\bul{Larger graphs without hidden vertices.} We took random connected graphs with a boundary edge at every
interior vertex: $150$ graphs with $5$ interior vertices, $4$ independent cycles
and lengths up to $5$, and $50$ graphs with $8$ interior vertices, $6$ cycles
and lengths up to $6$; $N\leqslant72$. All of them were found by Steps 1--3,
isometric to $\Omega$, in at most $0.5$~s; $41$ of them are not visible after gluing.

\bul{Larger graphs with hidden vertices.} We took random connected graphs with given numbers of interior vertices,
independent cycles and boundary edges; the boundary edges are attached to different vertices. The valences of the interior vertices, at least $3$, are distributed
at random, and the ends of the edges are joined at random; disconnected graphs are drawn again. The lengths are uniformly distributed. The
search was continued to its end, but for at most $1.28\cdot10^5$ elementary steps, i.e., choices of one edge or of one group of edges ending at the same new vertex. (A bound
on the number of steps, and not on the time, makes the results independent of the computer.) The results are given in Table~\ref{Tab random}; the times are those
until the first graph is found.

\begin{table}[h]
\centering
\footnotesize
\renewcommand{\arraystretch}{1.15}
\begin{tabular}{|r|r|r|r|r|r|r|r|r|r|}
\hline
\begin{tabular}{@{}c@{}}interior\\ vertices\end{tabular} & \begin{tabular}{@{}c@{}}of them\\ hidden\end{tabular} & cycles & $|\Gamma|$ &
\begin{tabular}{@{}c@{}}lengths\\ up to\end{tabular} & graphs & \begin{tabular}{@{}c@{}}not\\ visible\\ after gluing\end{tabular} &
\begin{tabular}{@{}c@{}}median, max.\\ time (s)\end{tabular} & \begin{tabular}{@{}c@{}}search\\ completed\end{tabular} &
\begin{tabular}{@{}c@{}}of them\\ unique\end{tabular}\\
\hline
5 & 1 & 4 & 4 & 4 & 100 & 25 & 0.02, 0.2 & 100 & 41\\
5 & 2 & 3 & 3 & 4 & 100 & 16 & 0.01, 0.1 & 100 & 55\\
5 & 4 & 3 & 1 & 4 & 100 & 17 & 0.01, 0.1 & 99 & 54\\
8 & 5 & 5 & 3 & 4 & 50 & 15 & 0.03, 0.1 & 44 & 19\\
10 & 6 & 5 & 4 & 4 & 30 & 6 & 0.06, 2.4 & 27 & 14\\
15 & 9 & 7 & 6 & 3 & 20 & 1 & 0.11, 0.6 & 17 & 9\\
20 & 12 & 9 & 8 & 3 & 10 & 2 & 0.45, 0.6 & 7 & 3\\
\hline
\end{tabular}
\caption{Random graphs with hidden vertices.}\label{Tab random}
\end{table}

\noindent A graph with the given response was found for all of them, in at most $3$~s. The time needed to complete
the search depends strongly on the graph: it grows with the number of graphs with the same response and is larger
if $|\Gamma|$ is small. For larger graphs this concerns the first graph as well: of $10$ random graphs with $30$ interior vertices, $20$ cycles, $18$ boundary edges and lengths
up to $3$, a graph with the given response was found within the same bound for $8$, in at most $13$~s.

\bul{Simple graphs.} We took $450$ random simple graphs with
$5$, $6$ and $8$ interior vertices, $4$ or $5$ cycles and $|\Gamma|=1,2,3$. For $388$ of them the search was completed within the same bound. For $382$ of
these graphs $\Omega$ is the only graph in $\mathcal G_1$ with its response. For the other $6$ all graphs found are related to $\Omega$ by gluing and, except $\Omega$,
have loops or parallel edges. Thus in all cases in which the search was completed $\Omega$ was the only
simple graph with its response. By Proposition~\ref{Prop simple} this is not always the case, but such pairs of graphs seem to be rare.

\section{Discussion}\label{sec discussion}

\subsection{Comparison with other methods}\label{ssec place}

We compare the procedure with the methods closest to it.

\bul{Leaf peeling.} This method finds the trees attached to the core and stops at the core. Step 2 does the same, but in one fixed space, without recalculation of the
data. Steps 3 and 4 continue the reconstruction inside the core.

\bul{Cutting the core at the contact points.} In \cite[Theorem~21.6]{Kurasov_book} the core is recovered, together with the potential and for general lengths, if the
contact points cut
it into trees which pairwise have disjoint Dirichlet spectra and at most one common vertex, and if no tree has two ends at the same vertex. We
do not find the potential, and the lengths are commensurable. However, in this case, where the condition on the spectra is never satisfied for zero potential, we need no
condition at all: hidden vertices, loops and parallel edges are admitted. The price
is that the answer is a list of graphs. That the list may contain more than one graph is a property of the problem and not of the method.

\bul{Discrete graphs.} In \cite{BIKL_2023,BILL_2023}, and for metric graphs with equal edges in \cite{BEILL_2024}, the two-points condition guarantees uniqueness
among the graphs which satisfy it. Here nothing is assumed, and uniqueness is not
guaranteed but is decided for each response. The two results complement each other. It would be interesting to compare the layers with the {\it extreme points} used there,
i.e., the unique nearest points of sets of vertices.

\bul{Graphs with equal spectral or scattering data.} The known pairs and families are constructed from symmetries or by special transformations. The procedure works in
the opposite direction: from one graph it finds all graphs with the same response. For example, from the response of the graph (1) in
Figure~\ref{Fig three} it gives (2) and (3).

\bul{Eikonal algebras.} For commensurable lengths the eikonal algebra cannot be used alone (Theorem~\ref{Th never}). It is determined by the pulses (Proposition~\ref{Prop Gram}), and Steps 1--4
compute only with the pulses. The role of the algebra is to explain these computations: it supplies the space of the
vertices, as a representation at $r=0$, and the arrival times. The eikonals of the
vertices already found give the order of the search: they show at which moment a pulse brings information on the next layer. The amplitudes give this information itself.
This separation of the data seems to be natural also outside the
class $\mathcal G_h$.

\subsection{Limitations and open questions}\label{ssec open}

\begin{enumerate}
\item {\it Uniqueness.} Two different simple graphs can have the same response, even if both of them are visible (Proposition~\ref{Prop simple}), and the
number of such graphs can be very large (Proposition~\ref{Prop blocks}). In the computations with random simple graphs such pairs did not occur, so they seem
to be rare. It would be desirable to find conditions, expressed in terms of the graph itself, under which a graph with hidden vertices is determined by its response.
\item {\it The structure of the set of solutions.} Are any two graphs with the same response related by gluing and by switchings like those of
Propositions~\ref{Prop switching}, \ref{Prop simple} and~\ref{Prop blocks}? These three propositions themselves are not sufficient. For example, take two graphs of total
length $9$ with a boundary edge of length $1$ at a vertex $x$. Let the first one have a loop of length $2$ at $x$, two edges of length $1$ from $x$ to $y$ and two loops of
length $2$ at $y$, and the second one four edges of length $1$ from $x$ to $y$ and a loop of length $4$ at $y$. They are obtained from the pair in
\cite[Fig.~1(c)]{KurasovEtAl_2025} if every edge is replaced by two parallel edges and the half-line by a boundary edge. The equal Titchmarsh--Weyl functions of that pair are
doubled, so the responses are the same. However, the reduced graphs are different, and none of the three propositions can be applied to a graph with this response. Indeed, all
pulses return at even times, so there are no loops of length $1$, which Proposition~\ref{Prop switching} requires, and Propositions~\ref{Prop simple} and~\ref{Prop blocks}
require a larger total length.
\item {\it Complexity.} The computations are carried out with matrices of order $N<|\Omega|/h$, so their cost depends on the lengths measured in units of $h$ and not only on the
number of vertices of $\Omega$. We have no bound for the number of partial graphs in Step 4. It would be natural to estimate it in terms of $|\Gamma|$, the number of
cycles and the number of graphs with the given response. The last number can grow faster than exponentially with the total length (Proposition~\ref{Prop blocks}),
so it is not always possible to list all solutions in a reasonable time.
\item {\it The step.} The number $h$ is assumed to be known. If $\Omega\in\mathcal G_h$, then $\Omega\in\mathcal G_{h/n}$ for all $n$, and in a larger class there may be
further graphs with the same response. How can the largest admissible step be found from the response, and
how does the list of solutions depend on $n$?
\item {\it Stability.} The procedure uses exact data, and the tests are equalities of rational numbers. For data with errors they have to be replaced by inequalities. Since the valences and the numbers $m_{xy}$ are integers and the total length is known, there is a positive distance between
the admissible values, but it becomes small for long graphs.
\item {\it General lengths.} Rationally independent and commensurable lengths are two extreme cases. Between them lie the graphs with lengths which are integer
combinations of several rationally independent numbers. Here the pulses arrive at times which are elements of a finitely generated group instead of $h\mathbb Z$. We
expect that both methods can be combined, but this remains to be done.
\item {\it Other vertex conditions.} The integers $\nu_v$, $m_{vw}$ are used in all tests, and they come from the Kirchhoff conditions. For other
conditions the vertices have to be recognized in another way.
\end{enumerate}

\appendix

\section{Proof of Theorem~\ref{Th never}}\label{sec proof never}

In this appendix the step $h$ is not normalized. The notation is that of Section~\ref{ssec fibers}. For $n<\dim \spc K_\gamma$ let $\beta_{\gamma,n}$ be the unit vector, determined up to sign, which
spans $\spc V_\gamma(n)\ominus \spc V_\gamma(n-1)$, so $P_{\gamma,n}$ is the projector onto it. By (\ref{Eq eikonal fiber}) the eikonal algebra of a graph in $\mathcal G_h$ is
determined by $h$ and by the projectors $P_{\gamma,n}$, known up to a unitary
map. Hence it suffices to show that $\Omega$ and $\Omega_p$ can be described with a common step by the same vectors $\beta_{\gamma,n}$.

Put
$$
\spc D_{\gamma,k}:={\rm span}\{\beta_{\gamma,2k},\beta_{\gamma,2k+1}\},\qquad
\spc D'_{\gamma,k}:={\rm span}\{\beta_{\gamma,2k-1},\beta_{\gamma,2k}\},\quad
\spc D'_{\gamma,0}:=\mathbb R\beta_{\gamma,0},
$$
where the vectors with indices $\geqslant\dim \spc K_\gamma$ are omitted.

\begin{lemma}\label{L blocks}
{\rm(i)} The involution $J$ preserves every $\spc D_{\gamma,k}$ and $Q$ every $\spc D'_{\gamma,k}$, and on the two-dimensional blocks they are not diagonal in the basis $\{\beta_{\gamma,n}\}$.

{\rm(ii)} Let $\widetilde J,\widetilde Q$ be symmetric orthogonal
involutions of a space containing the vectors $\beta_{\gamma,n}$, such that
$\widetilde Qe_\gamma=-e_\gamma$, $\widetilde J$ preserves $\spc D_{\gamma,k}$
and $\widetilde Q$ preserves $\spc D'_{\gamma,k}$ for all $\gamma,k$, and on
the two-dimensional blocks they are not diagonal in the basis
$\{\beta_{\gamma,n}\}$. Then the vectors $\beta_{\gamma,n}$ built from
$\widetilde J,\widetilde Q$ and $e_\gamma$ are the same.
\end{lemma}
\begin{proof}
(i) The space $\spc V_\gamma(2k+1)$ is spanned by the pairs of generators exchanged by
$J$, and $\spc V_\gamma(2k)$ by those exchanged by $Q$ and by $e_\gamma$.
Hence $J$ preserves $\spc V_\gamma(2k+1)\ominus \spc V_\gamma(2k-1)=\spc D_{\gamma,k}$, and
$Q$ preserves $\spc D'_{\gamma,k}$. If $J$ were diagonal on a
two-dimensional block, $\spc V_\gamma(2k)$ would be invariant under $J$ and
$Q$, and the spaces would stop growing there; the same for $Q$.

(ii) By induction: if the spaces $\spc V_\gamma(i)$, $i\leqslant n$, built from both pairs coincide, the next
generator is the image under $\widetilde J$ or $\widetilde Q$ of a
generator with a nonzero component along $\beta_{\gamma,n}$. It therefore
lies in $\spc V_\gamma(n+1)$ and has a nonzero component along $\beta_{\gamma,n+1}$.
\end{proof}

\begin{proof}[Proof of Theorem~\ref{Th never}]
1. {\it Two steps.} We compare the descriptions of $\Omega$ with the
steps $g:=h/2$ and $g/2$. Let $B,J,Q,\spc V_\gamma(n),\spc D_{\gamma,k}$ refer to the
step $g$. Color the vertices of the graph subdivided with the step $h$ white and the midpoints of its edges black. Every edge of
length $g$ joins a white and a black point; the points of $\Gamma$ are
white. Let $\Pi e_b:=e_b$ if $b$ starts at a white point and
$\Pi e_b:=-e_b$ if it starts at a black one. Then $\Pi J=-J\Pi$, $\Pi Q=Q\Pi$ and
$\Pi e_\gamma=e_\gamma$. Thus every generator is an eigenvector of $\Pi$,
and $w_{\gamma,2k}$, $w_{\gamma,2k+1}=Jw_{\gamma,2k}$ have different
eigenvalues. Therefore every $\beta_{\gamma,n}$ is an eigenvector of
$\Pi$. On the block $\spc D_{\gamma,k}$ the involution $J$ anticommutes with $\Pi$, so the block is two-dimensional and
\begin{equation}\label{Eq invariant D}
J\beta_{\gamma,2k}=\pm\beta_{\gamma,2k+1},\qquad J\spc D_{\gamma,k}=\Pi \spc D_{\gamma,k}=\spc D_{\gamma,k}.
\end{equation}

2. {\it The finer step.} With the step $g/2$ every edge $b\in B$ is
divided into the edge $b'$, which starts where $b$ does, and the
edge $b''$, which starts at the midpoint of $b$. Let
$\iota'e_b:=e_{b'}$ and $\iota''e_b:=e_{b''}$. The involutions
$J_1$, $Q_1$ for the step $g/2$ are
$$
J_1\iota'=\iota''J,\quad J_1\iota''=\iota'J,\qquad
Q_1\iota'=\iota'Q,\quad Q_1\iota''=\iota''J ;
$$
the last relation says that the wave passes the midpoint of $b$. The generators are therefore
$$
\iota'U^ke_\gamma,\quad \iota''JU^ke_\gamma,\quad \iota''U^ke_\gamma,\quad
\iota'JU^ke_\gamma,\qquad k=0,1,\dots,
$$
in this order, and their orthogonalization gives, up to signs,
$$
\iota'\beta_{\gamma,2k},\quad\iota''\beta_{\gamma,2k+1},\quad
\iota''\beta_{\gamma,2k},\quad\iota'\beta_{\gamma,2k+1}.
$$
Indeed, the spaces $\iota'\ell_2(B)$ and $\iota''\ell_2(B)$ are orthogonal to each other. In the first one the generators come in the order
$w_{\gamma,0},w_{\gamma,1},\dots$, in the second one $w_{\gamma,2k+1}$ comes before $w_{\gamma,2k}$. As long as the spaces $\spc V_\gamma(n)$ grow, the component of
$w_{\gamma,2k+1}$ orthogonal to $\spc V_\gamma(2k-1)$ is not zero: otherwise $w_{\gamma,2k}=Jw_{\gamma,2k+1}$ would lie in $\spc V_\gamma(2k-1)$ as well. It belongs to $\spc D_{\gamma,k}$
and is, by step 1, an eigenvector of $\Pi$ with the same eigenvalue as $\beta_{\gamma,2k+1}$. Hence it is proportional to $\beta_{\gamma,2k+1}$, and then $w_{\gamma,2k}$
gives $\beta_{\gamma,2k}$. The blocks of $Q_1$ are the subspaces $\iota'\spc D'_{\gamma,k}$ and
$\iota''\spc D_{\gamma,k}$.

3. {\it The graph $\Omega_p$.} Its waves are equal on the $p$ parallel
edges of every piece, since the permutations of these edges are
isometries fixing $\Gamma$. In the description of $\Omega_p$ with the
step $g/2$ replace the $p$ copies of a directed edge by the normalized sum of
their basis vectors. The span of these sums and of the other basis
vectors contains $e_\gamma$ and is invariant under both involutions, and
it is identified with the space $\ell_2$ for $\Omega$ with the step $g/2$.
The reversal of the edges is $J_1$. The scattering at the white points is
not changed. At a black point the wave passes along each of the $p$ edges, so the two normalized sums are exchanged, as for $\Omega$. At an end of the parallel edges, i.e., at the midpoint
of an edge of length $g$, the matrix $\frac2{p+1}\mathbf 1\mathbf 1^\top-I$ becomes, for the pair (normalized sum of the $p$ edges, single
edge),
$$
\begin{pmatrix}\rho&\tau\\ \tau&-\rho\end{pmatrix},\qquad
\rho=\frac{p-1}{p+1},\quad\tau=\frac{2\sqrt p}{p+1}.
$$
The edge $b''$ leads from the midpoint of $b$ to the end of $b$; it
belongs to the parallel edges if this end is black, i.e., if $b$ starts at a white point. Thus the scattering of $\Omega_p$ is
$$
\widetilde Q_1\iota'=\iota'Q,\qquad
\widetilde Q_1\iota''=\iota''(\rho\,\Pi+\tau J).
$$
By (\ref{Eq invariant D}), $\widetilde Q_1$ preserves
$\iota''\spc D_{\gamma,k}$, and it is not diagonal there, since $\tau\neq0$. On $\iota'\spc D'_{\gamma,k}$ it
coincides with $Q_1$, and $\widetilde Q_1e_\gamma=-e_\gamma$. By
Lemma~\ref{L blocks}\,(ii) the vectors $\beta_{\gamma,n}$ for $\Omega_p$ and $\Omega$
coincide, and so do the eikonal algebras.

4. {\it The responses.} The first pulse which returns to $\gamma$ in $\Omega_p$ is reflected from the first vertex, at the distance
$h/4$. It arrives at time $h/2$ with amplitude $\frac2{p+1}-1=-\rho\neq0$, which depends on $p$. For $\Omega$ the
first pulse arrives no earlier than at time $2h$.
\end{proof}

\clearpage
\section{Notation}\label{sec notation}

The table lists the main symbols in the order of the sections. The last column gives the section and, if there is one, the formula or the statement in which a symbol is
defined. Calligraphic letters denote spaces (and the class $\mathcal G_h$), the fraktur letter $\mathfrak E$ denotes the algebra, and most italic capitals denote operators and sets of vertices or edges. Symbols which are used only inside one proof or one example are not included.

\begin{center}
\footnotesize
\renewcommand{\arraystretch}{1.13}
\setlength{\tabcolsep}{4pt}
\begin{tabular}{|L{3.0cm}|L{9.6cm}|L{2.5cm}|}
\hline
{\bf Symbol} & {\bf Meaning} & {\bf Section}\\
\hline
\multicolumn{3}{|l|}{\it The graph}\\
\hline
$h$ & step: all edge lengths are multiples of $h$; $h=1$ in Sections~\ref{sec vertex space}--\ref{sec computations} & \ref{ssec problem}\\
$\mathcal G_h$ & class of compact connected graphs with edge lengths in $h\mathbb N$ and nonempty boundary & \ref{ssec results}\\
$\Omega$, $|\Omega|$ & metric graph, in general of the class $\mathcal G_h$; its total length & \ref{ssec results}\\
$\Gamma$, $\gamma$ & boundary, i.e., the set of vertices of valence one; its elements & \ref{ssec waves}\\
$V$ & set of interior vertices of the subdivided graph & \ref{ssec division}\\
$\nu_v$, $m_{vw}$ & valence of $v$; number of edges between $v$ and $w$, $m_{vv}$ being twice the number of loops at $v$ & \ref{ssec division}\\
$v(\gamma)$, $d(\cdot,\cdot)$ & vertex joined to $\gamma$; distance, measured by the number of edges & \ref{ssec division}\\
\hline
\multicolumn{3}{|l|}{\it Waves and response}\\
\hline
$f=\{f_\gamma\}$, $u^f$ & control; wave produced by $f$ & \ref{ssec waves}, (\ref{Eq system})\\
$R$, $\mathbf M(\lambda)$ & response operator; Titchmarsh--Weyl matrix & \ref{ssec waves}\\
$g_\gamma$, $k_\gamma$ & outgoing and incoming wave on the boundary edge at $\gamma$ & \ref{ssec pulses}, (\ref{Eq in out})\\
$M_j(\gamma',\gamma)$ & pulse: amplitude which arrives at $\gamma'$ at time $(j+1)h$ if a unit pulse was sent from $\gamma$ at time $0$ & \ref{ssec pulses}, (\ref{Eq pulses})\\
\hline
\multicolumn{3}{|l|}{\it Eikonals and fibers}\\
\hline
$\spc U^s_\gamma$, $P^s_\gamma$ & reachable set of $\gamma$ at time $s$; projector onto its closure & \ref{ssec eikonals}\\
$E_\gamma$, $\mathfrak E(\Omega)$ & eikonal of $\gamma$; eikonal algebra & \ref{ssec eikonals}, (\ref{Eq eikonal})\\
$B$, $\bar b$, ${\rm Out}(v)$ & set of directed edges; reversed edge; set of directed edges starting at $v$ & \ref{ssec fibers}\\
$e_b$, $e_\gamma$ & basis of $\ell_2(B)$; basis vector of the edge starting at $\gamma$ & \ref{ssec fibers}\\
$J$, $Q$, $U=QJ$ & reversal of the edges; scattering at the vertices; evolution in time $h$ & \ref{ssec fibers}\\
$p_b(r)$ & point of the edge $b$ at the distance $r$ from its beginning & \ref{ssec fibers}, (\ref{Eq field})\\
$t_n(r)$, $w_{\gamma,n}$ & arrival times in the fiber over $r$; generators, i.e., the corresponding vectors & \ref{ssec fibers}\\
$\spc V_\gamma(n)$, $P_{\gamma,n}$ & span of $w_{\gamma,0},\dots,w_{\gamma,n}$; projector onto $\spc V_\gamma(n)\ominus \spc V_\gamma(n-1)$ & \ref{ssec fibers}, Prop.~\ref{Prop fibers}\\
$\spc K_\gamma$, $\spc K$ & smallest space containing $e_\gamma$ and invariant under $J$, $Q$; sum of all $\spc K_\gamma$ & \ref{ssec fibers}\\
$\Omega_p$ & graph with the same eikonal algebra as $\Omega$ and a different response & \ref{ssec contains}, Th.~\ref{Th never}\\
\hline
\multicolumn{3}{|l|}{\it The space of the vertices}\\
\hline
$\ell_2(V)$, $\langle\cdot,\cdot\rangle$ & space of functions on $V$ with the inner product $\langle y,z\rangle=\sum_v\nu_v\,y(v)z(v)$ & \ref{ssec vertex space}\\
$A$ & transition operator of the random walk on $V$ killed at $\Gamma$ & \ref{ssec vertex space}\\
$\alpha_v$, $c_\gamma$ & vector of the vertex $v$, $\langle y,\alpha_v\rangle=y(v)$; $c_\gamma=\alpha_{v(\gamma)}$ & \ref{ssec vertex space}\\
$p_j$ & Chebyshev polynomials of the second kind & \ref{ssec vertex space}, (\ref{Eq wave at vertices})\\
$\spc H_\Gamma$, $N$ & span of all $A^jc_\gamma$ (the values of the waves on $V$); its dimension & \ref{ssec vertex space}\\
$P$, $a_v$ & projector onto $\spc H_\Gamma$; $a_v=P\alpha_v$ & \ref{ssec vertex space}\\
$\mu_j(\gamma',\gamma)$ & moments $\langle A^jc_\gamma,c_{\gamma'}\rangle$ & \ref{ssec moments}\\
$Q_\pm$ & projectors $\frac12(I\pm Q)$; $\ell_2(V)$ is identified with the range of $Q_+$ & \ref{ssec vertex fiber}\\
$\spc H_\gamma(k)$, $\Pi_{\gamma,k}$, $E^V_\gamma$ & span of $c_\gamma,\dots,A^{k-1}c_\gamma$; projector onto $\spc H_\gamma(k)\ominus \spc H_\gamma(k-1)$; eikonal at the vertices & \ref{ssec vertex fiber}, Prop.~\ref{Prop vertex fiber}\\
$\mathbf 1$ & function equal to $1$ on $V$ & \ref{ssec length}, Prop.~\ref{Prop length}\\
\hline
\multicolumn{3}{|l|}{\it The procedure}\\
\hline
$Y$, $Y_o$, $X$ & set of found vertices; found vertices with open edges; $X=V\setminus Y$ & \ref{ssec step passing}, \ref{ssec unknown part}\\
$z_v$, $o_v$ & sum of the vectors $\alpha_w$ over the open edges at $v$; number of these edges & \ref{ssec step passing}, (\ref{Eq open})\\
$\nu(X)$ & sum of the valences of the vertices in $X$ & \ref{ssec unknown part}\\
$P_X$, $A_X$ & projector of $\spc H_\Gamma$ onto $\{\alpha_v\,|\,\,v\in Y\}^\perp$; $A_X=P_XAP_X$ & \ref{ssec unknown part}, (\ref{Eq Phi})\\
$\Phi_{vw}(k)$, $\psi^k_v(x)$ & $\langle A_X^kz_v,z_w\rangle$, the moments of the unknown part; value of $A_X^kz_v$ at $x\in X$ & \ref{ssec unknown part}, (\ref{Eq Phi})\\
$F_{vw}(k)$, $T_n$ & $2^{k+1}\Phi_{vw}(k)$; adjacency matrix of the path with $n$ vertices & \ref{ssec step closing}\\
$X_j$, $s_v(x)$ & $j$-th layer; $s_v(x)=\nu_x\psi_v^{j-1}(x)$ for $x\in X_j$ & \ref{ssec step layers}, (\ref{Eq layer times}), (\ref{Eq source})\\
\hline
\multicolumn{3}{|l|}{\it Other graphs and potential}\\
\hline
$\Omega'$, $X'$, $\Phi'_{vw}$, \dots & another graph with the same response, and its objects & \ref{ssec proof main}\\
$q$, $R_q$ & potential on the edges; response operator with this potential & \ref{ssec potential}\\
(V1)--(V3) & conditions on the vectors $a_v$ of a graph with the given response & \ref{ssec criterion}, Th.~\ref{Th criterion}\\
\hline
\end{tabular}
\end{center}

\noindent {\it Terms:} leaf peeling, contact points, two-points condition (Section~\ref{ssec known}); core, hidden vertices (\ref{ssec known}, \ref{ssec accessible}); simple graph
(\ref{ssec results}); subdivided graph (\ref{ssec division}); fiber, generators (\ref{ssec fibers}); graphs with the same eikonal algebra (\ref{ssec contains}); moments (\ref{ssec moments});
eikonal coordinates (\ref{ssec vertex fiber}); found vertices (\ref{sec procedure}); open edges and vertices
(\ref{ssec step passing}, \ref{ssec unknown part}); chains (\ref{ssec step closing}); layers (\ref{ssec step layers}); visible graph (\ref{ssec criterion}); gluing, reduced graph
(\ref{ssec gluing}); switching, blocks (\ref{ssec switching}).

\section*{Acknowledgments}

The author is grateful to Dan Liberzon and to the T-SAIL laboratory (Technion Sea-Atmosphere Interactions Research Laboratory).

\smallskip
\noindent {\it Funding.} The author received no specific funding for this work.

\smallskip
\noindent {\it Conflict of interest.} The author declares no conflict of interest.

\smallskip
\noindent {\it Data availability.} The program, the scripts for all computations of this paper and their results are openly available at \url{https://doi.org/10.5281/zenodo.25601914} \cite{commensurable_reconstruction}.

\smallskip
\noindent {\it Use of AI tools.} The AI assistant Claude (Anthropic, model Opus 5.6) was used in the preparation of this paper: for drafting and editing the text, for developing and
checking proofs and examples, for finding and checking references, and for writing the program and the scripts of Section~\ref{sec computations}. All theoretical results have
been checked by the author, who has also tested the program with the scripts supplied with it and takes full responsibility for the content of the paper.

\let\standardbibliography\thebibliography
\renewcommand{\thebibliography}[1]{\standardbibliography{#1}\setlength{\itemsep}{1pt plus 1pt}}
\bibliographystyle{plain}
\bibliography{references}

\end{document}